\documentclass[aps,prd,twocolumn,superscriptaddress,nofootinbib,reprint,amsmath,amssymb,floatfix,nolongbibliography,showkeys]{revtex4-2}

\usepackage[utf8]{inputenc}
\usepackage[T1]{fontenc}
\usepackage{mathpazo}
\usepackage{graphicx}
\usepackage{xcolor}
\usepackage{physics}
\usepackage{placeins}
\usepackage[colorlinks=true,linkcolor=blue,citecolor=blue,urlcolor=blue]{hyperref}
\usepackage{orcidlink}
\graphicspath{{figures/}}

\begin{document}

\title{Instability of Einstein-scalar-Gauss-Bonnet wormholes with a dynamical throat shell}

\author{Takol Tangphati \,\orcidlink{0000-0002-6818-8404}}
\email{takoltang@gmail.com}
\affiliation{School of Science, Walailak University, Thasala, Nakhon Si Thammarat, 80160, Thailand}
\affiliation{Research Center for Theoretical Simulation and Applied Research in Bioscience and Sensing, Walailak University, Thasala, Nakhon Si Thammarat, 80160, Thailand}

\author{Ayan Banerjee\,\orcidlink{0000-0003-3422-8233}}
\email{ayanbanerjeemath@gmail.com}
\affiliation{Astrophysics \& Cosmology Research Unit, School of Mathematics, Statistics and Computer Science, University of KwaZulu--Natal, Durban 4000, South Africa}

\author{Anirudh Pradhan
\orcidlink{0000-0002-1932-8431}}
\email{pradhan.anirudh@gmail.com}
\affiliation{Centre for Cosmology, Astrophysics and Space Science,
GLA University, Mathura-281\,406, Uttar Pradesh, India}

\author{Rashed Abu Hammour \orcidlink{0009-0003-2066-5552}}
\email{r.abuhammour@ammanu.edu.jo}
\affiliation{Faculty of Technical Education, Hourani Center for Applied Scientific Research, \\Al-Ahliyya Amman University, Amman, Jordan}

\begin{abstract}
Einstein-scalar-Gauss-Bonnet wormholes need a thin shell of matter at the throat, yet earlier
stability analyses either froze the throat or ignored the shell, and reached opposite conclusions. We give the shell its
own action, with a tension, a curvature term $\lambda_0F(\phi)\bar R$ and scalar-dependent dust, derive the junction
conditions from the total action, and solve the radial perturbations of the bulk and the shell together, through a
gauge-invariant master equation with throat conditions exactly quadratic in the frequency. Our main result is that on
the dilatonic backgrounds that are stable with a fixed throat area, this stability does not survive once the shell
action determines the boundary conditions: a shell with the curvature term and a shell of tension and dust alone both
admit a growing radial mode, confirmed by time evolution. For the latter the growth rate closely follows the scale set by the
area junction alone, which approaches the surface gravity $\kappa\simeq1/(2r_0)$ of the would-be horizon near the
black-hole limit. The throat equations become degenerate at two values of $\lambda_0$, given in closed form, and the
growth rate is unbounded as either is approached. Wormholes with $F=\alpha\phi^2$ are linearly unstable on every
hyperbolic background we computed, with $\Omega\eta_0\approx0.27$--$0.42$ at $\alpha/\eta_0^2=0.30$; at weaker coupling the
problem loses hyperbolicity in a layer at or near the throat. A polytropic fluid on the shell does not remove the
instability for any sampled shell whose dust has positive rest mass.
\end{abstract}
\maketitle
\section{Introduction}
\label{sec:intro}

Traversable wormholes connect two asymptotically flat regions through a throat that light and matter can cross
in finite time~\cite{Morris:1988cz,Morris:1988tu,Visser:1995cc}. Keeping such a throat open requires a violation of the
null energy condition, not only in the symmetric case but for a generic static throat~\cite{Hochberg:1997wp}. In general
relativity the violation is supplied by exotic matter, the simplest example being a phantom scalar field, which
supports the Ellis--Bronnikov wormhole~\cite{Ellis:1973yv,Bronnikov:1973fh}. These solutions are unstable. A linear
analysis finds a single growing radial mode whose time scale is set by the size of the throat~\cite{Gonzalez:2008wd},
and nonlinear evolutions show the throat either collapsing to a black hole or expanding, depending on the
perturbation~\cite{Shinkai:2002gv,Gonzalez:2008xk}. For a massless scalar every static, spherically symmetric solution, including all such
wormholes, is unstable~\cite{Bronnikov:2011if}, and so are the wormholes with a scalar potential studied in
Ref.~\cite{Bronnikov:2012ch}. An earlier claim of stability~\cite{ArmendarizPicon:2002km} rested on perturbations required to vanish at the throat,
and the unstable mode appears once this restriction is lifted~\cite{Gonzalez:2008wd}. The
treatment of the throat matters: the radial potential has a pole there in any gauge~\cite{Bronnikov:2011if}, and a
gauge-invariant formulation regular at the throat recovers modes that a naive boundary condition
hides~\cite{Cremona:2019wbw,Bronnikov:2026sv}.

Higher-curvature corrections offer a way around the need for exotic matter, because the effective stress-energy
tensor they generate can violate the energy conditions near the throat. Wormholes have been constructed in this spirit
in $f(R)$ gravity~\cite{Lobo:2009ip} and in higher-dimensional Einstein--Gauss--Bonnet (EGB)
gravity~\cite{Bhawal:1992sz,Maeda:2008nz,Mehdizadeh:2015jra}, where for suitable couplings the matter at the throat
respects the weak or even the dominant energy condition. Their dynamics has been studied in two ways. Nonlinear
evolutions of ghost-supported wormholes in five- and six-dimensional EGB gravity show that the throat still collapses or
expands, with a threshold that depends on the Gauss--Bonnet coupling~\cite{Shinkai:2017xkx}. Thin-shell wormholes, in which two exterior solutions are glued at a
shell of matter~\cite{Visser:1989kh}, have been analysed through the equation of motion of the shell radius on a fixed
bulk~\cite{Poisson:1995sv,Eiroa:2008ky,Garcia:2011aa,Dias:2010uh}, including in EGB
gravity~\cite{Richarte:2007zz,Kokubu:2015spa,Kokubu:2020jvt} and in scalar--tensor theories~\cite{Eiroa:2025stw}.
In that approach the bulk is not perturbed, and the stability depends on the equation of state of the shell.

In four dimensions the Gauss--Bonnet term contributes to the dynamics only through a coupling to a scalar field.
Einstein-scalar-Gauss-Bonnet (EsGB) theories, with action~\eqref{eq:action} below, arise in the low-energy limit of
string theory with the dilatonic coupling $F\propto e^{-\phi}$~\cite{Kanti:1995vq}, and with couplings such as
$F=\alpha\phi^2$ they produce the spontaneous scalarization of black holes and neutron
stars~\cite{Doneva:2017bvd,Silva:2017uqg,Antoniou:2017acq}; see Ref.~\cite{Doneva:2022ewd} for a review. Their black
holes have been studied extensively for stability, both through linear radial and nonradial
perturbations~\cite{Blazquez-Salcedo:2016enn,Blazquez-Salcedo:2018jnn} and through nonlinear
evolutions~\cite{Ripley:2019irj,East:2021bqk}, which revealed a further feature: in strong-coupling regions the field
equations can lose hyperbolicity, so that the initial-value problem is ill posed~\cite{Ripley:2019hxt,Ripley:2019irj};
the same happens in the radial perturbation equation of small scalarized black holes, where the coefficient of the
second time derivative becomes negative outside the horizon~\cite{Blazquez-Salcedo:2018jnn}. This is
an issue addressed for weak coupling by modified harmonic formulations~\cite{Kovacs:2020ywu,East:2021bqk}.

EsGB theories also admit wormholes without exotic matter in the bulk, in which the coupling $F(\phi)\mathcal G$
provides the violation of the null energy condition~\cite{Kanti:2011jz,Kanti:2011yv}. They were first found for the dilatonic
coupling~\cite{Kanti:2011jz,Kanti:2011yv} and later for general coupling functions, including
$F=\alpha\phi^2$~\cite{Antoniou:2019awm} and theories with a scalar self-interaction~\cite{Ibadov:2020ajr}; their
slowly rotating generalizations have recently been constructed to second order in the spin~\cite{Murodov:2026}. A smooth continuation of these
solutions through the throat runs into curvature singularities. Regular, reflection-symmetric wormholes are instead
built by gluing two copies of the exterior solution at the throat, where the jumps in the derivatives of the metric and
scalar field are supported by a thin shell of matter whose dust component has positive energy
density~\cite{Kanti:2011yv,Antoniou:2019awm}. The shell is therefore part of the wormhole, and any statement about
the wormhole's dynamical stability must say what the shell does.

Whether EsGB wormholes are stable has remained contested. Kanti, Kleihaus and Kunz reduced the radial perturbations
of the dilatonic wormholes to a single equation for the scalar perturbation in a gauge that fixes the areal radius,
demanded that this perturbation stay finite at the throat, and found a linearly stable region at small values of the
coupling and of the throat parameter $f_0$~\cite{Kanti:2011yv}. Cuyubamba, Konoplya and Zhidenko pointed out that this
condition fixes the size of the throat and decouples the two sides of the wormhole. Allowing the throat radius to
vary and imposing outgoing waves at both infinities, they found an exponentially growing mode for every value of the
coupling~\cite{Cuyubamba:2018jdl}. The two analyses share one feature: neither gives the matter on the throat an
equation of motion. In the first the shell is assumed to adjust passively to any bulk perturbation; in the second the
perturbation equation is continued through the throat as if no shell were there. Conversely, the thin-shell analyses
above give the shell an equation of motion but freeze the bulk. They include thin-shell wormholes in five-dimensional
EGB and Einstein--Maxwell--Gauss--Bonnet gravity~\cite{Thibeault:2005ha,Richarte:2007zz,Mazharimousavi:2010bm,Kokubu:2015spa,Kokubu:2020jvt}
and in the regularised four-dimensional EGB theory~\cite{Godani:2022tsw,Zhang:2023tsw}, but none includes a dynamical
scalar coupled to the Gauss--Bonnet term. For the quadratic coupling we have found no stability analysis: the
wormholes were constructed in Ref.~\cite{Antoniou:2019awm}, which leaves their stability to future work, and later
studies added a scalar potential~\cite{Ibadov:2020ajr} or slow rotation~\cite{Murodov:2026} without a dynamical
stability analysis.

In this paper we give the shell its own dynamics. We describe it by an action on the throat containing a tension, a
term $F(\phi)\bar R$ of the kind used in Refs.~\cite{Kanti:2011yv,Antoniou:2019awm} and dust whose rest mass may depend on
the scalar, derive the junction conditions from the total action, and solve the radial perturbations of the bulk and the
displacement of the shell together for a general coupling $F(\phi)$, through a gauge-invariant master variable that is
regular at the throat and throat conditions exactly quadratic in the frequency, so that the problem can be posed both as
an eigenvalue and as an initial-value problem. We find that the wormholes with $F=\alpha\phi^2$ are linearly unstable,
with $\Omega\eta_0\simeq0.42$ and $0.30$ for the two shells at $\alpha/\eta_0^2=0.30$ and a growing mode for every curvature
coefficient of the shell we tried, and that at weaker coupling the radial problem loses hyperbolicity in a layer at or
near the throat. With the throat held fixed our equations reproduce the stability boundary of Ref.~\cite{Kanti:2011yv}, but
on the same exterior backgrounds this stability does not survive once the shell action determines the boundary
conditions: wormholes on the stable side develop a growing mode for both shells, and for the shell of tension and dust its
rate approaches the surface gravity $\kappa\simeq1/(2r_0)$ of the would-be horizon near the black-hole limit. The
instability of Ref.~\cite{Cuyubamba:2018jdl} is a bulk mode without a shell and arises by a different mechanism.

Sections~\ref{sec:setup} and~\ref{sec:shell} present the static wormholes and the shell, Sec.~\ref{sec:perturbations} the
perturbation equations, Sec.~\ref{sec:results} the results, and Sec.~\ref{sec:conclusions} our conclusions. We use $G=c=1$
and set $\eta_0=1$ unless stated otherwise.
\section{Theory and static wormholes}
\label{sec:setup}
We consider the EsGB action
\begin{equation}
\begin{gathered}
S=\frac{1}{16\pi}\int\dd^4x\,\sqrt{-g}\,\Big[R-\tfrac12\,\partial_\mu\phi\,\partial^\mu\phi+F(\phi)\,\mathcal{G}\Big],\\
\mathcal{G}=R^2-4R_{\mu\nu}R^{\mu\nu}+R_{\mu\nu\rho\sigma}R^{\mu\nu\rho\sigma},
\end{gathered}
\label{eq:action}
\end{equation}
with $G=c=1$, signature $(-,+,+,+)$ and a general coupling function $F(\phi)$. Our main case is the quadratic coupling
$F=\alpha\phi^2$ with $\phi\to0$ at infinity, which admits $\phi=0$ and underlies spontaneous scalarization of black
holes~\cite{Doneva:2017bvd,Silva:2017uqg}; for the comparison with Refs.~\cite{Kanti:2011yv,Cuyubamba:2018jdl} we also
use the dilatonic coupling $F=\alpha e^{-\phi}$. All equations in Secs.~\ref{sec:setup}--\ref{sec:perturbations} hold for
general $F$. Static wormholes and their radial perturbations are described by the spherically symmetric metric
\begin{equation}
\begin{split}
\dd s^2 ={}& -e^{A(t,\eta)}\dd t^2 + e^{B(t,\eta)}\dd\eta^2\\
&+ 2K(t,\eta)\,\dd t\,\dd\eta + e^{C(t,\eta)}\dd\Omega^2 ,\quad \phi=\phi(t,\eta).
\end{split}
\label{eq:td-metric}
\end{equation}
The off-diagonal function $K$ vanishes on the background and in our gauge, but its field equation (the $t\eta$
equation) is needed, so we keep $K$ to first order. For a diagonal metric the Riemann tensor has six independent
components,
\begin{align}
\mathcal{K}_1&\equiv R^{t\eta}{}_{t\eta},\quad
\mathcal{K}_2\equiv R^{t\theta}{}_{t\theta},\quad
\mathcal{K}_3\equiv R^{\eta\theta}{}_{\eta\theta},\nonumber\\
\mathcal{K}_4&\equiv R^{\theta\varphi}{}_{\theta\varphi}=e^{-C}-\tfrac14e^{-B}C'^2+\tfrac14e^{-A}\dot C^2,\nonumber\\
\mathcal{K}_5&\equiv R^{t\theta}{}_{\eta\theta}=\tfrac14e^{-A}\big(2\dot C'+C'\dot C-A'\dot C-\dot BC'\big),\nonumber\\
\mathcal{K}_6&\equiv R^{\eta\theta}{}_{t\theta}=-e^{A-B}\mathcal{K}_5 ,
\end{align}
with a dot for $\partial_t$ and a prime for $\partial_\eta$, in terms of which
\begin{equation}
\begin{gathered}
R=2(\mathcal{K}_1+\mathcal{K}_4)+4(\mathcal{K}_2+\mathcal{K}_3),\\
\mathcal{G}=8\Big[\mathcal{K}_1\mathcal{K}_4+2\big(\mathcal{K}_2\mathcal{K}_3-\mathcal{K}_5\mathcal{K}_6\big)\Big].
\end{gathered}
\label{eq:RG}
\end{equation}
the second relation following from $\mathcal G=\tfrac14\delta^{a_1a_2a_3a_4}_{b_1b_2b_3b_4}R^{b_1b_2}{}_{a_1a_2}
R^{b_3b_4}{}_{a_3a_4}$. Integrating over the sphere,
\begin{equation}
\begin{split}
S&=\frac14\int\dd t\,\dd\eta\;\mathcal{L},\\
\mathcal{L}&=e^{(A+B)/2+C}\Big[R-\tfrac12\big(e^{-B}\phi'^2-e^{-A}\dot\phi^2\big)+F(\phi)\,\mathcal{G}\Big]\\
&\quad+\mathcal{L}_K,
\end{split}
\label{eq:Lred}
\end{equation}
where $\mathcal{L}_K$ collects the terms linear in $K$. By symmetric criticality the variations of
Eq.~\eqref{eq:Lred} with respect to $A$, $B$, $C$, $\phi$ and $K$ give the $tt$, $\eta\eta$, angular, scalar and
$t\eta$ equations, $E_A$, $E_B$, $E_C$, $E_\phi$ and $E_K$. Because $\mathcal L$ is linear in second derivatives, the
Euler--Lagrange operator contains $\partial_t^2\,\partial\mathcal L/\partial\ddot X+\partial_\eta^2\,\partial\mathcal
L/\partial X''+\partial_t\partial_\eta\,\partial\mathcal L/\partial\dot X'$, and the third and fourth derivatives these
generate cancel, as in any Lovelock-type theory. All expressions were derived with computer algebra and checked against
a direct computation of $R$ and $\mathcal G$. Two facts are used repeatedly: $E_B$ contains no second derivatives (it is
the Hamiltonian constraint of the radial evolution), and every term of $E_K$ carries one time derivative, so its
linearisation about a static background is proportional to the frequency.

Static, reflection-symmetric wormholes are written as~\cite{Antoniou:2019awm,Murodov:2026}
\begin{equation}
\begin{gathered}
A=f_0(\eta),\qquad B=f_1(\eta),\qquad \phi=\bar\phi(\eta),\\
C=\bar C(\eta)\equiv f_1(\eta)+\ln(\eta^2+\eta_0^2),
\end{gathered}
\label{eq:bgmetric}
\end{equation}
i.e.\ $\dd s^2=-e^{f_0}\dd t^2+e^{f_1}[\dd\eta^2+(\eta^2+\eta_0^2)\,\dd\Omega^2]$, with the throat at $\eta=0$. The
angular, $tt$ and scalar equations are solved for $(f_0'',f_1'',\bar\phi'')$, and the constraint $E_B$, imposed on the
initial data, stays below $10^{-9}$ at $\alpha/\eta_0^2=0.30$ and below $4\times10^{-8}$ along the coupling scan of
Sec.~\ref{sec:res-quad}. The metric functions are even in $\eta$, with $f_1'(0)=0$ so that the areal radius
$e^{\bar C/2}$ is minimal and $\bar C'(0)=0$; the scalar has $\bar\phi(0)=\phi_c$ and a nonzero slope
$\bar\phi'(0^+)=\phi_1$, so $f_0'$ and $\bar\phi'$ jump across the throat and the jumps are carried by the shell of
Sec.~\ref{sec:shell}. At $\eta=0$ the terms of $E_B$ containing $\bar C'$ drop out, leaving
\begin{equation}
\begin{gathered}
\tfrac14\eta_0^2\phi_1^2e^{f_1(0)}-2F_\phi(\phi_c)\,\phi_1\,f_0'(0^+)+e^{f_1(0)}=0\\
\Longrightarrow\;\;
f_0'(0^+)=\frac{(\eta_0^2\phi_1^2+4)\,e^{f_1(0)}}{8F_\phi(\phi_c)\,\phi_1}.
\end{gathered}
\label{eq:throatcond}
\end{equation}
[Eq.~(11) of Ref.~\cite{Murodov:2026} for $F=\alpha\phi^2$]. With $F_\phi=0$ the constraint has no solution at a throat,
which is the statement that a throat violates the null energy condition. Given $(\alpha,\phi_c)$ the throat data are
$f_1(0)$ and $\phi_1$, and $f_0(0)$ only rescales $t$. At large $\eta$ the coupling terms decay and
\begin{equation}
\begin{gathered}
f_0=-\frac{2M}{\eta}+\mathcal{O}(\eta^{-2}),\qquad f_1=\frac{2M}{\eta}+\mathcal{O}(\eta^{-2}),\\
\bar\phi=-\frac{D}{\eta}+\mathcal{O}(\eta^{-2}),
\end{gathered}
\label{eq:asym}
\end{equation}
with mass $M$ and scalar charge $D$ (sign convention of Ref.~\cite{Murodov:2026}). We impose
$f_1+\eta f_1'=\bar\phi+\eta\bar\phi'=0$ at the outer boundary, find $(f_1(0),\phi_1)$ by Newton iteration, fit $M$
from $f_0$ and shift $f_0$ so that $f_0(\infty)=0$. Nodeless wormholes with $\phi_\infty=0$ exist in a bounded range of
the coupling~\cite{Antoniou:2019awm}; at $\phi_c=0.45$ ours cover $0.229\leq\alpha/\eta_0^2\leq0.347$, in agreement with the
boundaries $0.2289$ and $0.3467$ of Ref.~\cite{Murodov:2026}.

\begin{figure*}[t]
\centering
\includegraphics[width=\textwidth]{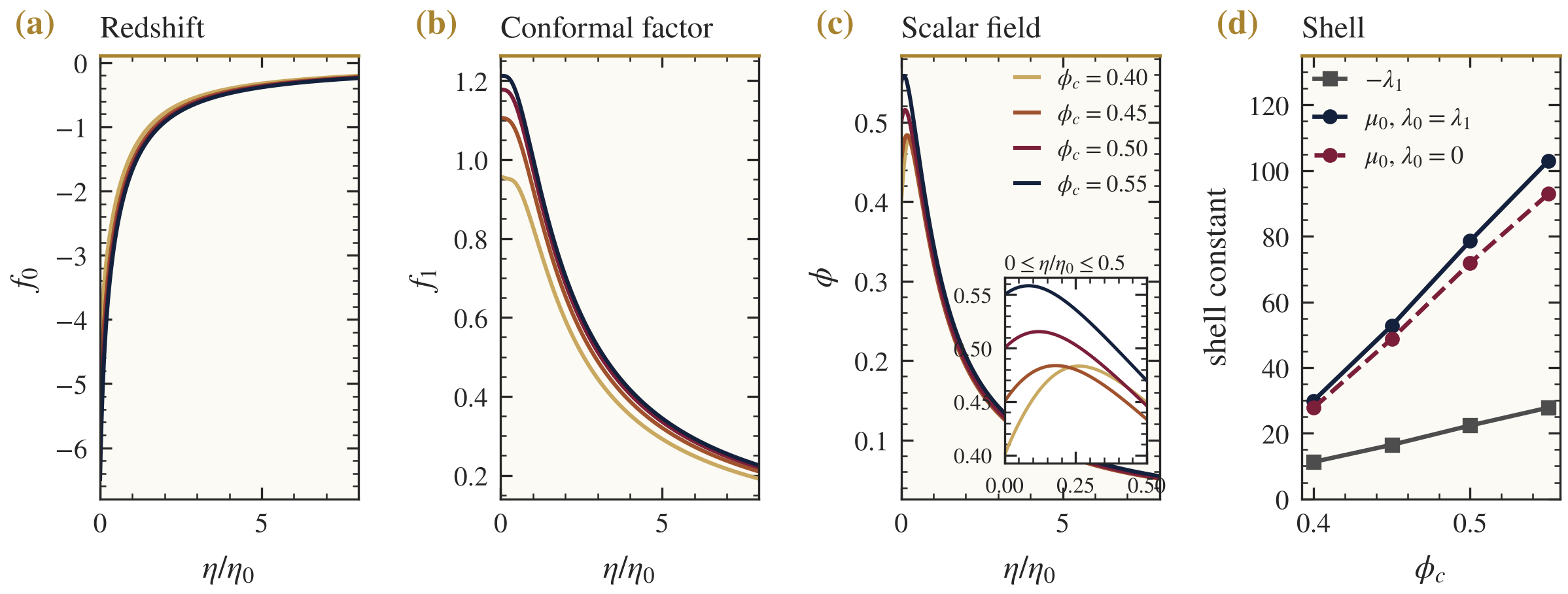}
\caption{Static wormholes with $F=\alpha\phi^2$ at $\alpha/\eta_0^2=0.30$. (a)--(c) Metric functions $f_0$, $f_1$
and the scalar field against the radial coordinate for four values of $\phi_c$; the inset in (c) resolves the
maximum of the scalar near the throat, $0\le\eta/\eta_0\le0.5$. (d) Shell constants fixed by the
static junction conditions: the tension parameter $-\lambda_1$ and the rest mass $\mu_0$ for the two shells.}
\label{fig:bg}
\end{figure*}

Most results are for $\alpha/\eta_0^2=0.30$ and $\phi_c=0.40$--$0.55$, the family of Ref.~\cite{Murodov:2026}
(Table~\ref{tab:bg}, Fig.~\ref{fig:bg}). The redshift is small at the throat, $f_0(0)$ between $-4.3$ and $-6.5$, the
conformal factor has its maximum there, and the scalar rises to a maximum at $\eta\approx0.1$--$0.3\,\eta_0$ before
decaying without a node. With the outer boundary $\eta=160\,\eta_0$ of Ref.~\cite{Murodov:2026} our mass, charge and
throat radius agree with their Table~I to the digits printed; Table~\ref{tab:bg} and all results below use backgrounds
integrated to $\eta=800\,\eta_0$, which differ by at most $7\times10^{-5}$. The coupling scan follows the family at
$\phi_c=0.45$ from $\alpha/\eta_0^2=0.231$ to $0.345$.

\begin{table*}[t]
\centering
\caption{Static wormholes with $F=\alpha\phi^2$ at $\alpha/\eta_0^2=0.30$: throat data, mass $M$, scalar charge $D$,
areal radius of the throat $R_{\rm th}=e^{\bar C(0)/2}$, and the shell constants fixed by the static junction conditions
(Sec.~\ref{sec:shell}) at $\eta=0$ (they do not depend on the choice of $\mu(\phi)$), for the $\lambda_0=\lambda_1$ shell and for
$\lambda_0=0$. The tension $\lambda_1$ is the same for both shells; it equals
$-(4+\phi_1^2)e^{f_1(0)/2}/(4F_\phi\phi_1)$ for $\eta_0=1$. Backgrounds integrated to $\eta=800\,\eta_0$; all lengths in
units of $\eta_0$.}
\label{tab:bg}
\begin{tabular}{ccccccccccc}
\hline
 & & & & & & & \multicolumn{2}{c}{$\lambda_0=\lambda_1$} & \multicolumn{2}{c}{$\lambda_0=0$}\\
$\phi_c$ & $f_1(0)$ & $\phi_1$ & $M$ & $D$ & $R_{\rm th}$ & $\lambda_1$ & $\mu_0$ & $\mu_1$ & $\mu_0$ & $\mu_1$\\
\hline
0.40 & 0.956013 & 0.661571 & 0.820228 & $-0.429579$ & 1.612856 & $-11.2695$ & 29.90 & 2.13 & 27.74 & $-8.68$\\
0.45 & 1.105714 & 0.406785 & 0.897603 & $-0.411193$ & 1.738212 & $-16.4808$ & 52.79 & 1.41 & 48.78 & $-16.39$\\
0.50 & 1.177526 & 0.273569 & 0.939371 & $-0.419311$ & 1.801758 & $-22.3645$ & 78.58 & 0.99 & 71.87 & $-25.85$\\
0.55 & 1.212423 & 0.201790 & 0.964473 & $-0.437882$ & 1.833472 & $-27.8138$ & 103.01 & 0.74 & 92.92 & $-35.97$\\
\hline
\end{tabular}
\end{table*}

For $F=\alpha e^{-\phi}$ the shift $\phi\to\phi+s$, $\alpha\to\alpha e^{s}$ is a symmetry, used to set $\phi_c=0$. To
compare with Ref.~\cite{Kanti:2011yv} we use their variables: the throat radius $r_0=\eta_0e^{f_1(0)/2}$, the coupling
$\alpha e^{-\phi_\infty}/r_0^2$, and their throat parameter $f_0=1/[1+\tfrac12f_1''(0)]$ (their $g_{ll}$ at the throat),
with $f_1''(0)$ from the throat expansion [Eq.~(16) of Ref.~\cite{Antoniou:2019awm}]. Near the black-hole limit $f_0\to1$
the function $f_1''$ varies on a scale of order $10^{-5}\eta_0$ next to the throat and must be evaluated at $\eta=0$
itself. When $f_0$ appears as a number below it is this parameter, not $f_0(\eta)$. Frequencies are quoted as $\Omega
r_0$, and a mode $e^{\Omega t}$ corresponds to $\sigma^2r_0^2=-(\Omega r_0)^2$ in their notation.

\section{The throat shell}
\label{sec:shell}
Continued to $\eta<0$ by reflection, the solutions have jumps in $f_0'$ and $\bar\phi'$ at $\eta=0$, where a thin shell
must sit~\cite{Kanti:2011yv,Antoniou:2019awm}. Because the Gauss--Bonnet term is quadratic in curvature the Israel
conditions~\cite{Israel:1966rt} do not apply, and integrating a second-order equation across a jump produces products of
step and $\delta$ functions~\cite{Davis:2002gn}. We avoid this with a first-order form of the reduced action. In
Eq.~\eqref{eq:Lred} at $K=0$, $A''$ and $C''$ appear linearly and $B''$ and $\phi''$ not at all. Writing
$\mathcal{L}=\mathcal{G}_AA''+\big(\mathcal{G}_C+2FA'C'e^{\frac{A-3B}{2}+C}\big)C''+\dots$, with
\begin{equation}
\begin{split}
\mathcal{G}_A={}&-4F\,e^{\frac{A-B}{2}}-e^{\frac{A-B}{2}+C}\\
&+F\big(C'^2e^{\frac{A-3B}{2}+C}-\dot C^2e^{-\frac{A+B}{2}+C}\big),\\
\mathcal{G}_C={}&2F\big(\dot A\dot C-\dot C^2-2\ddot C\big)e^{-\frac{A+B}{2}+C}-2e^{\frac{A-B}{2}+C},
\end{split}
\end{equation}
we remove the second radial derivatives in two steps ($D_\eta$ is the total radial derivative). Since $\mathcal{G}_A$
depends on $C'$ but not $A'$, subtracting $D_\eta(A'\mathcal{G}_A)$ removes $A''$ and adds
$-2FA'C'e^{\frac{A-3B}{2}+C}C''$, which cancels the opposite term in the coefficient of $C''$ (it comes from
$16\mathcal K_2\mathcal K_3$ in Eq.~\eqref{eq:RG}); the remaining coefficient $\mathcal{G}_C$ depends on neither $A'$
nor $C'$, and subtracting $D_\eta(C'\mathcal{G}_C)$ removes $C''$. The result,
$\mathcal{L}_1=\mathcal{L}-D_\eta(A'\mathcal{G}_A)-D_\eta(C'\mathcal{G}_C)$, has only first radial derivatives, the same
Euler--Lagrange equations (verified along the numerical backgrounds), and reduces to $\sqrt{-g}R$ up to a total derivative
for $F\to0$. With the radial momenta
\begin{equation}
\Pi_X \equiv \frac{\partial\mathcal{L}_1}{\partial X'} - D_t\,\frac{\partial\mathcal{L}_1}{\partial \dot X'},
\qquad X\in\{A,C,\phi\},
\label{eq:momenta}
\end{equation}
the field equations take the conservation form
\begin{equation}
E_X=\Big[\frac{\partial\mathcal{L}_1}{\partial X}-D_t\frac{\partial\mathcal{L}_1}{\partial\dot X}
+D_t^2\frac{\partial\mathcal{L}_1}{\partial\ddot X}\Big]-D_\eta\Pi_X ,
\label{eq:consform}
\end{equation}
where the bracket has at most first radial derivatives and stays bounded across a jump. On a static configuration
\begin{align}
\Pi_A&=4F_\phi\phi'\,e^{\frac{A-B}{2}}-F_\phi C'^2\phi'\,e^{\frac{A-3B}{2}+C}+C'\,e^{\frac{A-B}{2}+C},\nonumber\\
\Pi_C&=-2F_\phi A'C'\phi'\,e^{\frac{A-3B}{2}+C}+(A'+C')\,e^{\frac{A-B}{2}+C},\label{eq:Pistatic}\\
\Pi_\phi&=4F_\phi A'\,e^{\frac{A-B}{2}}-F_\phi A'C'^2\,e^{\frac{A-3B}{2}+C}-\phi'\,e^{\frac{A-B}{2}+C}.\nonumber
\end{align}
Away from it the momenta acquire terms in $\dot A$, $\dot C$, $\ddot A$, $\ddot C$, $\dot C'$ and $\dot\phi$; the second
time derivatives, which carry the $\Omega^2$ dependence of the throat conditions, enter only through
\begin{equation}
\begin{aligned}
\delta\Pi_C&\supset e^{C-\frac{A+B}{2}}\big[2FC'(\ddot A+\ddot B)+4(F_\phi\phi'-FC')\ddot C\big],\\
\delta\Pi_\phi&\supset 4F_\phi C'e^{C-\frac{A+B}{2}}\,\ddot C,
\end{aligned}
\label{eq:accel}
\end{equation}
with background coefficients, and $\Pi_A$ contains none. Adding $D_\eta\Lambda(A,B,C,\phi)$ to $\mathcal{L}_1$ shifts
$\Pi_X$ by the continuous $\partial\Lambda/\partial X$, and adding $D_t\Theta$ leaves it unchanged, so the junction
conditions do not depend on the choice of first-order form.

On the shell the induced metric is $\dd s_\Sigma^2=-e^{A}\dd t^2+e^{C}\dd\Omega^2$, with Ricci scalar
\begin{equation}
\frac{\sqrt{-h}\,\bar R}{\sin\theta} = e^{-A/2+C}\Big(2e^{A-C}-\dot A\dot C+\tfrac32\dot C^2+2\ddot C\Big),
\label{eq:shellR}
\end{equation}
which reduces to $2e^{A/2}$ for a static shell. We take $S_\Sigma=\frac14\int\dd t\,\ell$ with
\begin{equation}
\begin{split}
\ell ={}& -\lambda_1\,e^{A/2+C} - 2\lambda_0\,F(\phi)\,\frac{\sqrt{-h}\,\bar R}{\sin\theta}\\
&- \mu(\phi)\,e^{A/2}- \kappa_{\rm p}\,e^{A/2+(1-\Gamma)C}.
\end{split}
\label{eq:shell}
\end{equation}
A surface tension $\sigma$ gives $\lambda_1=16\pi\sigma$. The second term is the induced-curvature term $F(\phi)\bar R$
used for these wormholes in Refs.~\cite{Kanti:2011yv,Antoniou:2019awm}, with a free coefficient $\lambda_0$; it is not
the Myers term~\cite{Myers:1987yn}, since the total derivatives removed in passing to $\mathcal L_1$ already play the
role of the Gibbons--Hawking and Myers terms (see Ref.~\cite{Padilla:2012ze} for general scalar--tensor theories). $N$
dust particles of scalar-dependent rest mass $m(\phi)$ give $\mu=4Nm$, which gives the shell a scalar charge; we expand
$\mu(\phi)=\mu_0+\mu_1(\phi-\phi_c)+\tfrac12\mu_2(\phi-\phi_c)^2$. A polytropic fluid with energy density
$\kappa n^\Gamma$, $n=N/(4\pi e^{C})$, gives the last term, with $\kappa_{\rm p}=16\pi\kappa(N/4\pi)^\Gamma$ and pressure
$p=(\Gamma-1)\kappa n^\Gamma$; we set $\kappa_{\rm p}=0$ except in the pressure scan of Sec.~\ref{sec:res-moving}. Our
shell action has the opposite overall sign to Ref.~\cite{Antoniou:2019awm}, so our $\lambda_0$, $\lambda_1$ are minus
theirs up to normalisation, and the choice $\lambda_0=\lambda_1$ (their dust example) is the same in both conventions. The
time derivatives in Eq.~\eqref{eq:shellR} make the $\lambda_0$ term dynamical and produce the $\Omega^2$ terms of the
perturbed junction conditions; for a static shell it only renormalises $\mu\to\mu+4\lambda_0F$.

Varying the total action $\frac14\int\dd t\,\dd\eta\,\mathcal{L}_1+\frac14\int\dd t\,\ell|_{\eta=0}$ gives
$E_X+\delta(\eta)\,\delta\ell/\delta X=0$, with $\delta\ell/\delta X=\partial\ell/\partial X-D_t\,\partial\ell/\partial\dot
X+D_t^2\,\partial\ell/\partial\ddot X$. Integrating across the throat with Eq.~\eqref{eq:consform}, and using that
$\Pi_X$ is odd for even configurations,
\begin{equation}
2\,\Pi_X(t,0^+) = \frac{\delta\ell}{\delta X}(t),\qquad X\in\{A,C,\phi\}.
\label{eq:junction}
\end{equation}
There is no condition from $B$, since $E_B$ has no second radial derivatives and $\ell$ does not depend on $B$. With
$\kappa_{\rm p}=0$,
\begin{align}
\frac{\delta\ell}{\delta A}&=-\tfrac12\lambda_1e^{\frac A2+C}-\tfrac12\mu(\phi)\,e^{\frac A2}-2\lambda_0F\,e^{\frac A2}\nonumber\\
&\quad-\tfrac12\lambda_0F\,\dot C^2e^{-\frac A2+C}-2\lambda_0F_\phi\,\dot C\dot\phi\,e^{-\frac A2+C},\nonumber\\
\frac{\delta\ell}{\delta C}&=-\lambda_1e^{\frac A2+C}+\lambda_0\,e^{C-\frac A2}\Big[F\big(\dot A\dot C-\dot C^2-2\ddot C\big)\nonumber\\
&\quad+2F_\phi\big(\dot A\dot\phi-\dot C\dot\phi-2\ddot\phi\big)-4F_{\phi\phi}\dot\phi^2\Big],\label{eq:shellvar}\\
\frac{\delta\ell}{\delta\phi}&=-\mu'(\phi)\,e^{\frac A2}\nonumber\\
&\quad-\lambda_0F_\phi\big(4e^{A-C}-2\dot A\dot C+3\dot C^2+4\ddot C\big)e^{-\frac A2+C}.\nonumber
\end{align}
On the background Eq.~\eqref{eq:junction} is linear in the shell constants; with $A_{\rm th}=f_0(0)$, $C_{\rm th}=\bar
C(0)$ and the background momenta at $0^+$,
\begin{equation}
\begin{split}
\lambda_1&=-2\Pi_C\,e^{-A_{\rm th}/2-C_{\rm th}},\\
\mu_0&=-4\Pi_A\,e^{-A_{\rm th}/2}-\lambda_1e^{C_{\rm th}}-4\lambda_0F(\phi_c),\\
\mu_1&=-2\Pi_\phi\,e^{-A_{\rm th}/2}-4\lambda_0F_\phi(\phi_c).
\end{split}
\label{eq:shellconst}
\end{equation}
For the $\lambda_0=\lambda_1$ shell, $\lambda_1$ is computed first and inserted for $\lambda_0$. The tension is fixed by
$\Pi_C$ alone and is the same for every $\lambda_0$, which shifts only the rest mass and its slope. The curvature $\mu_2$
is not fixed by the background; we use a linear ($\mu_2=0$) or exponential ($\mu_2=\mu_1^2/\mu_0$) rest mass, which
changes the growth rates by less than $10^{-3}$. On every background $\lambda_1<0$ (i.e.\ $\sigma<0$) and $\mu_0>0$ (positive dust rest mass). Since the
split into tension, curvature term and dust is a choice of description, the physical content is the total, which the
$A$ condition fixes independently of $\lambda_0$:
\begin{equation}
\lambda_1e^{C_{\rm th}}+\mu_0+4\lambda_0F(\phi_c)=-16\,F_\phi(\phi_c)\,\phi_1\,e^{-f_1(0)/2},
\label{eq:shelltotal}
\end{equation}
The left side is $16\pi e^{C_{\rm th}}\rho_\Sigma$, with $\rho_\Sigma$ (and $p_\Sigma$) the surface energy density
(and pressure) of the whole shell, and the right side is negative whenever $F_\phi\phi_1>0$, as on all our backgrounds
($-1.57$, $-1.01$, $-0.73$ and $-0.58$ for $\phi_c=0.40$--$0.55$). For a null vector
$k^\mu=U^\mu+\cos\theta\,n^\mu+\sin\theta\,e^\mu$, built from the shell velocity $U^\mu$, its unit normal $n^\mu$ and a unit
tangent $e^\mu$, $T^\Sigma_{\mu\nu}k^\mu k^\nu=(\rho_\Sigma+p_\Sigma\sin^2\theta)\,\delta(x)$, with $x$ the proper distance
from the shell. The combination $\rho_\Sigma+p_\Sigma$ has no tension contribution and is positive
($\mu_0+4\lambda_0F>0$), so the intrinsic null energy condition holds; for radial null vectors, $\theta=0$, the
contraction is $\rho_\Sigma\,\delta(x)<0$, so the four-dimensional distributional null energy condition fails for radial
null vectors and the weak energy condition is violated, as for negative-tension thin-shell
wormholes~\cite{Kokubu:2015spa} and symmetric thin-shell wormholes in scalar--tensor theories~\cite{Eiroa:2025stw}. If the
tension and curvature terms are counted as part of the gravitational action~\cite{Kanti:2011yv,Antoniou:2019awm}, the
remaining dust has positive energy density. The constants grow roughly linearly with $\phi_c$ (Table~\ref{tab:bg},
Fig.~\ref{fig:bg}(d)); on the dilatonic backgrounds of Sec.~\ref{sec:res-moving} they are much larger, $\lambda_1$
between $-133$ and $-790$ and $\mu_0$ up to $3\times10^3$.

\section{Radial perturbations}
\label{sec:perturbations}

\subsection{Gauge-invariant master equation}
\label{sec:hyp}
Under $\xi^\mu=(\xi^t,\xi^\eta,0,0)$ the radial perturbations change as
\begin{equation}
\begin{split}
\delta A&\to\delta A+\xi^\eta f_0'+2\dot\xi^t,\quad
\delta B\to\delta B+\xi^\eta f_1'+2\xi^{\eta\prime},\\
\delta C&\to\delta C+\bar C'\,\xi^\eta,\qquad\;
\delta\phi\to\delta\phi+\bar\phi'\,\xi^\eta,\\
\delta K&\to\delta K+e^{f_1}\dot\xi^\eta-e^{f_0}\xi^{t\prime}.
\end{split}
\label{eq:gaugetr}
\end{equation}
and we choose
\begin{equation}
\delta B = 0, \qquad \delta K = 0 .
\label{eq:gauge}
\end{equation}
The more common choice $\delta C=0$, used in Refs.~\cite{Kanti:2011yv,Cuyubamba:2018jdl}, cannot be reached at the
throat, since it needs $\xi^\eta=-\delta C/\bar C'$ with $\bar C'(0)=0$; imposing it anyway fixes the throat area by
hand, which is the root of the disagreement between these references. The gauge~\eqref{eq:gauge} leaves
$\xi^\eta=h(t)\,e^{-f_1/2}$ and $\xi^{t\prime}=\dot h\,e^{f_1/2-f_0}$, which for $h=e^{\Omega t}$ generates the pure-gauge
solution
\begin{equation}
\begin{gathered}
c_{\rm g}=e^{-f_1/2}\bar C',\qquad q_{\rm g}=e^{-f_1/2}\bar\phi',\\
a_{\rm g}'=\big(e^{-f_1/2}f_0'\big)'+2\Omega^2 e^{f_1/2-f_0},
\end{gathered}
\label{eq:puregauge}
\end{equation}
plus a constant shift of $a$ (a reparametrisation of $t$). On $\eta>0$ this is an exact bulk solution, but not a gauge
mode of the wormhole: $\xi^\eta$ is even under $\eta\to-\eta$, whereas a reflection-preserving gauge vector is odd, so
Eq.~\eqref{eq:puregauge} moves the throat off $\eta=0$. Its amplitude $\zeta$ is the physical displacement of the shell,
the thin-shell degree of freedom of Ref.~\cite{Poisson:1995sv}, and the junction conditions decide whether it is excited;
the linear growth of $\delta A$ it carries ($a_{\rm g}'\to2\Omega^2e^{f_1/2-f_0}$) is a coordinate effect with no
gauge-invariant content. Under the residual transformation $c\to c+\zeta\bar C'e^{-f_1/2}$ and $q\to q+\zeta\bar
\phi'e^{-f_1/2}$, so
\begin{equation}
\psi \equiv \bar C'\,q - \bar\phi'\,c
\label{eq:psi}
\end{equation}
is invariant. It is related to the variable $\chi=r\,\delta\phi-(r^2/l)\bar\phi'\delta r$ of Ref.~\cite{Cuyubamba:2018jdl}
by $\psi=(2l/r^3)\chi$, with $r^2=l^2+r_0^2$; the factor $l$ cancels the $1/l$ in $\chi$, so $\psi$ is finite at the throat,
\begin{equation}
\psi(0^\pm)=\mp\phi_1\,c(0).
\end{equation}
For even perturbations $c(0)$, the relative change of the throat area, is gauge invariant, and the fixed-throat condition
of Ref.~\cite{Kanti:2011yv} is $c(0)=0$, i.e.\ $\psi(0)=0$ (Sec.~\ref{sec:res-bench}).

We substitute $A=f_0+\epsilon\,a(\eta)e^{\Omega t}$, $C=\bar C+\epsilon\,c(\eta)e^{\Omega t}$,
$\phi=\bar\phi+\epsilon\,q(\eta)e^{\Omega t}$, $B=f_1$, $K=0$, and keep terms linear in $\epsilon$. The coefficient of
$a$ vanishes in every equation on a static background (below $3\times10^{-12}$ numerically). The $t\eta$ equation
carries an overall factor $\Omega$, and its coefficient $K_{c'}/\Omega$ is bounded away from zero (between $-3.4\times10^3$
and $-11.7$ for $0<\eta\leq40\,\eta_0$), so it gives
\begin{equation}
c'=\gamma_c\,c+\gamma_q\,q+\gamma_{q'}\,q',\qquad \gamma_j=-K_j/K_{c'},
\label{eq:step1}
\end{equation}
with $\Omega$-independent ratios. With it the $tt$ equation holds identically (to $10^{-15}$), since the radial derivative
of the momentum constraint generates the linearised Hamiltonian constraint, and the $\eta\eta$ equation gives $a'$
algebraically,
\begin{equation}
a'=\beta_c\,c+\beta_q\,q+\beta_{q'}\,q',\qquad \beta_j=-\big(B_j+B_{c'}\gamma_j\big)/B_{a'} .
\label{eq:step3}
\end{equation}
The scalar equation then becomes a second-order equation for $q$,
\begin{equation}
\mathcal{N}\,q''+\mathcal{M}_{q'}\,q'+\mathcal{M}_q\,q+\mathcal{M}_c\,c=0 ,
\label{eq:master}
\end{equation}
in which $\mathcal{N}$ is $\Omega$-independent and $\Omega^2$ enters linearly, only through the gauge-invariant
combination~\eqref{eq:psi}: $\partial_{\Omega^2}(\mathcal M_qq+\mathcal M_cc)=-\mathcal N q_\sigma\psi/\bar C'$, with
\begin{equation}
q_\sigma\equiv-\partial_{\Omega^2}\mathcal M_q/\mathcal N
\label{eq:qsigma}
\end{equation}
(numerically to $10^{-10}$), as the pure-gauge solution requires. In flat space Eq.~\eqref{eq:master} becomes
$q''-\Omega^2q=0$, so $q_\sigma\to+1$. The angular equation then holds identically ($10^{-12}$--$10^{-15}$), by the
contracted Bianchi identity. Equations~\eqref{eq:step1} and~\eqref{eq:master} form a third-order system for $(c,q,q')$,
with $a$ from Eq.~\eqref{eq:step3}; the pure-gauge solution satisfies them to $7\times10^{-8}$ and $3\times10^{-5}$, the
latter limited by numerical third derivatives of the background. At large $\eta$ the system reduces to
$q''+\frac2\eta q'-\Omega^2q=0$, whose decaying solution $q\simeq e^{-\Omega\eta}/\eta$ is the outer boundary condition.

In terms of $\psi$ the system collapses to a single wave equation,
\begin{equation}
q_\sigma^\psi(\eta)\,\partial_t^2\psi=\psi''+A_1(\eta)\,\psi'+A_0(\eta)\,\psi ,
\label{eq:psimaster}
\end{equation}
or $\psi''+A_1\psi'+(A_0-q_\sigma^\psi\Omega^2)\psi=0$ for modes $e^{\Omega t}$, with $\Omega$-independent coefficients. They
follow by reduction of order with the pure-gauge solution. Writing the system as $v'=Jv$ for $v=(c,q,q')$, we have
$\psi=r_0\cdot v$, $\psi'=r_1\cdot v$ and $\psi''=r_2\cdot v$, with
\begin{equation}
\begin{split}
r_0&=(-\bar\phi',\,\bar C',\,0),\\
r_1&=r_0'+r_0J=(-\bar\phi''-\bar\phi'\gamma_c,\;\bar C''-\bar\phi'\gamma_q,\;\bar C'-\bar\phi'\gamma_{q'}),\\
r_2&=r_1'+r_1J ,
\end{split}
\label{eq:rows}
\end{equation}
where $r_2$ contains the coefficients of Eq.~\eqref{eq:master} divided by $\mathcal N$. The pure-gauge vector
$v_{\rm g}=e^{-f_1/2}\big(\bar C',\,\bar\phi',\,\bar\phi''-\tfrac12f_1'\bar\phi'\big)$ has $\psi\equiv0$, so $r_i\cdot v_{\rm
g}=0$ and $\ell_0r_0+\ell_1r_1+\ell_2r_2=0$ with $\ell_0=\det(r_1,r_2,v_{\rm g})$, $\ell_1=\det(r_2,r_0,v_{\rm g})$ and
$\ell_2=\det(r_0,r_1,v_{\rm g})$, which gives
\begin{equation}
A_1=\frac{\ell_1}{\ell_2},\qquad A_0-q_\sigma^\psi\Omega^2=\frac{\ell_0}{\ell_2},\qquad
q_\sigma^\psi=q_\sigma\Big(1-\frac{\bar\phi'\gamma_{q'}}{\bar C'}\Big).
\label{eq:closedform}
\end{equation}
These are closed forms in the background (to third derivatives) and the coefficients of Eqs.~\eqref{eq:step1}
and~\eqref{eq:master}; $\ell_2$ is $\Omega$-independent and positive for all $\eta$ on every background we computed. They
agree with a pointwise fit to numerical bulk solutions to seven digits. Table~\ref{tab:master} lists them on the benchmark
background: at the throat $A_1=-11.46$, $A_0=82.41$ and $q_\sigma^\psi=167.6$, and at large $\eta$, $\eta A_1\to4$,
$\eta^2A_0\to2$ and $q_\sigma^\psi\to1$, the flat-space wave equation for $\psi\sim q/\eta$. Equation~\eqref{eq:psimaster}
is the EsGB generalisation of the master equation of Ref.~\cite{Cuyubamba:2018jdl}, in a variable finite at the throat.

\begin{table*}[t]
\centering
\caption{Coefficients of the master equation~\eqref{eq:psimaster} and of Eq.~\eqref{eq:step1} on the benchmark background,
$F=\alpha\phi^2$, $\alpha/\eta_0^2=0.30$, $\phi_c=0.45$ ($\eta_0=1$), from the closed forms~\eqref{eq:closedform}. The
first row is at $\eta=10^{-6}$. $q_\sigma$ is the coefficient~\eqref{eq:qsigma} of the $q$ equation, which vanishes at the
throat with $\bar C'$.}
\label{tab:master}
\begin{tabular}{rrrrrrrr}
\hline
$\eta$ & $A_1$ & $A_0$ & $q_\sigma^\psi$ & $q_\sigma$ & $\gamma_c$ & $\gamma_q$ & $\gamma_{q'}$\\
\hline
$10^{-6}$ & $-11.464$ & 82.409 & 167.57 & 0.0021 & 7.1617 & 2.0335 & $-0.35745$\\
0.01 & $-10.761$ & 73.427 & 148.84 & 17.871 & 6.6726 & 1.9217 & $-0.36096$\\
0.03 & $-9.5467$ & 60.132 & 119.42 & 38.028 & 5.8585 & 1.7379 & $-0.36677$\\
0.1 & $-6.1349$ & 36.702 & 71.335 & 53.905 & 4.0199 & 1.3382 & $-0.37484$\\
0.3 & 0.00075 & 9.5480 & 59.072 & 65.970 & 1.8380 & 0.84621 & $-0.32382$\\
1 & 1.4133 & 1.0499 & 11.845 & 12.239 & 0.23917 & 0.22902 & $-0.11538$\\
3 & 1.0463 & 0.16059 & 2.9332 & 2.9354 & $-0.14280$ & 0.024491 & $-0.0086331$\\
10 & 0.37919 & 0.018135 & 1.4179 & 1.4179 & $-0.082069$ & 0.0020586 & $-1.347\times10^{-4}$\\
30 & 0.13123 & 0.0021545 & 1.1260 & 1.1260 & $-0.031337$ & $2.284\times10^{-4}$ & $-2.00\times10^{-6}$\\
\hline
\end{tabular}
\end{table*}

\begin{figure*}[t]
\centering
\includegraphics[width=\textwidth]{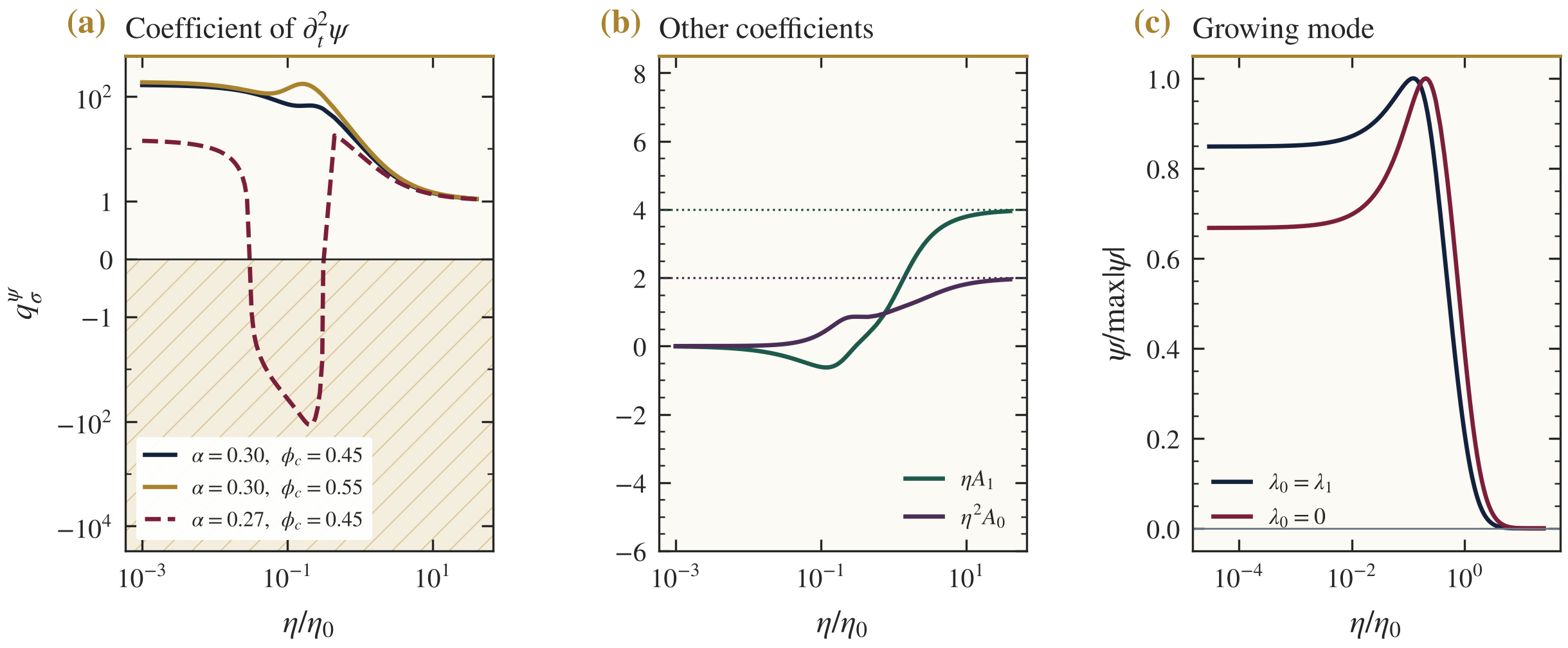}
\caption{The master equation~\eqref{eq:psimaster} and its growing mode, for $F=\alpha\phi^2$. (a) Coefficient
$q^\psi_\sigma$ of $\partial_t^2\psi$ against $\eta$ for two hyperbolic backgrounds ($\alpha/\eta_0^2=0.30$) and one
non-hyperbolic background ($\alpha/\eta_0^2=0.27$, dashed), on a symmetric-log scale. (b) $\eta A_1$ and $\eta^2A_0$ at
$\alpha/\eta_0^2=0.30$, $\phi_c=0.45$; dashed lines are the flat-space limits $4$ and $2$. (c) Profile $\psi(\eta)$ of
the dominant growing mode for the two shells at $\alpha/\eta_0^2=0.30$, $\phi_c=0.45$, normalised to its maximum.}
\label{fig:master}
\end{figure*}

\begin{figure*}[t]
\centering
\includegraphics[width=\textwidth]{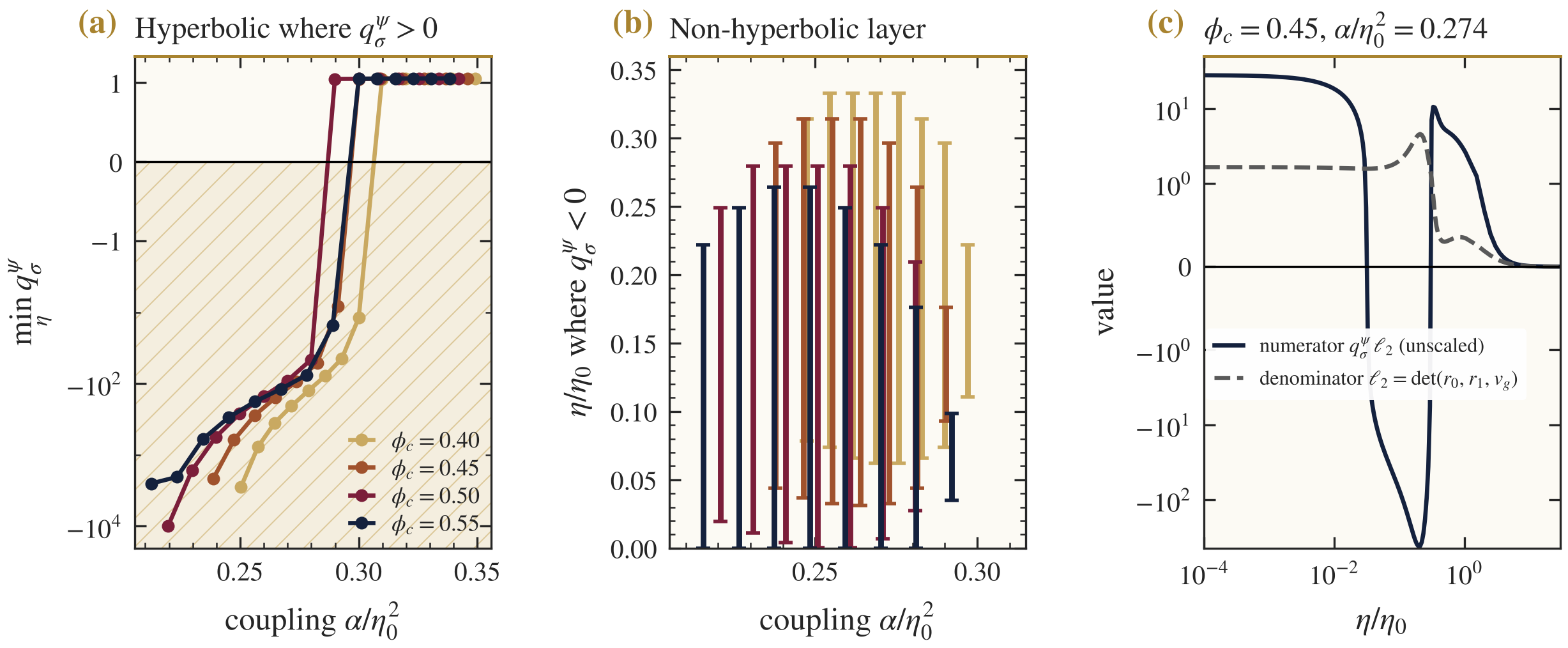}
\caption{Hyperbolicity of the radial problem for $F=\alpha\phi^2$, from the coefficient $q^\psi_\sigma$ of
$\partial_t^2\psi$ in Eq.~\eqref{eq:psimaster}. (a) Minimum of $q^\psi_\sigma$ over $\eta$ against the coupling, for four values
of $\phi_c$ (symmetric-log scale); the problem is hyperbolic only where the minimum is positive (hatched: $q^\psi_\sigma<0$). (b) The range of $\eta$
in which $q^\psi_\sigma<0$, for each $\phi_c$ (bars offset in $\alpha$ for legibility, with end markers); bars that start at $0$ reach the throat. (c) At
$\phi_c=0.45$, $\alpha/\eta_0^2=0.274$: numerator $q^\psi_\sigma\ell_2$ and denominator
$\ell_2=\det(r_0,r_1,v_g)$ of $q^\psi_\sigma$, Eq.~\eqref{eq:closedform}, both unscaled, on a symmetric-log axis. The sign
changes are zeros of the numerator; $\ell_2$ stays positive.}
\label{fig:hyp}
\end{figure*}

Equation~\eqref{eq:psimaster} is a wave equation only where $q_\sigma^\psi>0$, and we use $q_\sigma^\psi$ as the
hyperbolicity diagnostic; $q_\sigma$ has the same sign at every $\eta$ (the factor in Eq.~\eqref{eq:closedform} is
positive on all our backgrounds) but vanishes at the throat. Where $q_\sigma^\psi<0$ the problem is elliptic in
$(t,\eta)$, the initial-value problem is ill posed and growth rates are unbounded. On the hyperbolic backgrounds
$q_\sigma^\psi$ is large near the throat ($168$ at $\phi_c=0.45$, $190$ at $0.55$), where the redshift is small, and falls
to $1.09$ at $\eta=40\,\eta_0$ [Fig.~\ref{fig:master}(a,b)]. Figure~\ref{fig:hyp} maps it for the quadratic coupling. At
$\alpha/\eta_0^2=0.30$ it is positive for $\phi_c=0.45$--$0.55$ and negative between $\eta=0.11$ and $0.22\,\eta_0$
(minimum $-12$) for $\phi_c=0.40$. At weaker coupling it becomes negative in a layer next to the throat: at $\phi_c=0.45$
from $\eta\approx0.03$--$0.09$ to $0.18$--$0.31\,\eta_0$, with minimum falling from $-8$ at $\alpha/\eta_0^2=0.291$ to
$-2\times10^3$ at $0.239$ ($-116$ at $0.27$, between $0.031$ and $0.290\,\eta_0$); for $\phi_c=0.55$, and $\phi_c=0.50$ near
$\alpha/\eta_0^2=0.25$, it reaches the throat, and the deepest value is $-1\times10^4$ ($\phi_c=0.50$,
$\alpha/\eta_0^2=0.220$). The layer closes between $\alpha/\eta_0^2=0.300$ and $0.310$ for $\phi_c=0.40$, $0.291$ and
$0.300$ for $0.45$, $0.280$ and $0.290$ for $0.50$, and $0.289$ and $0.300$ for $0.55$. The sign changes are zeros of the
numerator of $q^\psi_\sigma$ (the $\Omega^2$ coefficient of $-\ell_0$), not poles [Fig.~\ref{fig:hyp}(c)]. In the
non-hyperbolic region the eigenvalue problem has an unbounded ladder of real growing modes with the WKB spacing
$\pi/\int\!\sqrt{-q^\psi_\sigma}\,\dd\eta$ (predicted $1.622$ and $1.921$, found $1.62$ and $1.92$ at $\alpha/\eta_0^2=0.270$
and $0.276$). Kanti et al.\ left stability undecided for the dilatonic wormholes above
$\alpha/r_0^2\simeq0.05$~\cite{Kanti:2011yv}, where by analogy the problem would not be hyperbolic (we have not computed
$q^\psi_\sigma$ there); loss of hyperbolicity is also found in nonlinear shift-symmetric scalar--Gauss--Bonnet
evolutions~\cite{Ripley:2019hxt} and, closest to our case, outside the horizon of small scalarized black
holes~\cite{Blazquez-Salcedo:2018jnn}. We report growth rates only where the problem is hyperbolic.

\subsection{Junction conditions and numerical method}
\label{sec:numerics}
Linearising Eq.~\eqref{eq:junction} gives three conditions $J_A$, $J_C$, $J_\phi$ at $\eta=0^+$, linear in
$(a,a',c,c',q,q')$, with $\delta\dot X\to\Omega x$, $\delta\ddot X\to\Omega^2x$ and $\delta\dot X'\to\Omega x'$. $J_A$ vanishes for
every bulk solution (to $10^{-15}$): it is the integral of the Hamiltonian constraint across the shell. A constant shift of
$a$ leaves $J_C$ and $J_\phi$ unchanged, and the pure-gauge solution gives $J_C,J_\phi\neq0$, so the shell displacement is
coupled to the bulk. The curvature term enters through the acceleration terms~\eqref{eq:accel} and the $\Omega^2$ terms of
Eq.~\eqref{eq:shellvar}, e.g.\ $-2\lambda_0\Omega^2\big(Fc+2F_\phi q\big)e^{-A_{\rm th}/2+C_{\rm th}}$ in $\delta\ell/\delta C$,
which act as a shell inertia proportional to $\lambda_0F$. For $F\to0$, $\bar\phi=0$ the bulk is Schwarzschild, written in
the coordinates of Eq.~\eqref{eq:bgmetric} as $e^{f_1}(\eta^2+\eta_0^2)=r^2$ with $r=(s+M)^2/(2s)$ and
$s=K(\eta+\sqrt{\eta^2+\eta_0^2})/\eta_0$; for a shell of tension and dust the static conditions reproduce the symmetric
thin-shell wormhole of Poisson and Visser~\cite{Poisson:1995sv}, and $J_C$ has the root $\Omega^2=-\tfrac12V''(a)(1-2M/a)$,
with $V(a)=1-2M/a-(2\pi a\sigma)^2$, to $10^{-9}$ for six shells with $a/M=2.25$--$5$. This tests the $\Omega^2$ terms of
the junction conditions independently of the Gauss--Bonnet coupling.

We split every bulk solution at the throat as $v=v_\psi+\zeta v_{\rm g}$, with the representative $v_\psi$ fixed by $q(0)=0$
and $a(0)=0$. Since $\bar C'(0)=0$ and $q_{\rm g}(0)=e^{-f_1(0)/2}\phi_1$, the throat variables are
\begin{equation}
\psi_0=-\phi_1c(0),\quad \psi_0'=r_1(0)\cdot v(0),\quad \zeta=\frac{e^{f_1(0)/2}}{\phi_1}\,q(0),
\label{eq:throatmap}
\end{equation}
with $r_1$ from Eq.~\eqref{eq:rows} (another representative changes the coefficients below but not the roots). Each of
the two remaining conditions takes the form
\begin{equation}
\big(u_0+u_2\Omega^2\big)\psi_0+b\,\psi_0'+\big(v_0+v_2\Omega^2\big)\zeta=0 ,
\label{eq:throatbc}
\end{equation}
with constant coefficients, exactly quadratic in $\Omega$ (fit residuals $10^{-15}$), the absence of odd powers reflecting
time-reversal symmetry. With $\Omega^2\to\partial_t^2$ they are two coupled ordinary differential equations for
$\psi(t,0)$ and $\zeta(t)$, which with Eq.~\eqref{eq:psimaster} define a complete initial-value problem.
Table~\ref{tab:throatcoef} gives the coefficients on the benchmark background; with Table~\ref{tab:master} they reproduce
the growth rates of Sec.~\ref{sec:results}.

\begin{table}[t]
\centering
\caption{Coefficients of the throat conditions~\eqref{eq:throatbc} at $\eta=0$ on the benchmark background
($\alpha/\eta_0^2=0.30$, $\phi_c=0.45$, exponential $\mu$), for the area ($C$) and scalar ($\phi$) junctions, normalised as
$2\delta\Pi_X-\delta(\delta\ell/\delta X)$, with $\zeta$ defined by Eq.~\eqref{eq:throatmap}. The roots of the coupled
problem are $\Omega\eta_0=0.421739$ and $0.037379$ ($\lambda_0=\lambda_1$) and $0.297893$ ($\lambda_0=0$).}
\label{tab:throatcoef}
\begin{tabular}{lrrrrr}
\hline
row & $u_0$ & $u_2$ & $b$ & $v_0$ & $v_2$\\
\hline
\multicolumn{6}{l}{$\lambda_0=\lambda_1$}\\
$C$ & 425.747 & $-4870.40$ & 4.74965 & $-14.5042$ & $-7.07773$\\
$\phi$ & 152.358 & 74.3475 & 0 & $-4.76817$ & 61.1564\\
\multicolumn{6}{l}{$\lambda_0=0$}\\
$C$ & 425.747 & $-5080.95$ & 4.74965 & $-14.5042$ & 171.090\\
$\phi$ & 152.358 & $-1797.20$ & 0 & $-4.02395$ & 61.1564\\
\hline
\end{tabular}
\end{table}

For ${\rm Re}\,\Omega>0$ the decaying bulk solutions form a two-dimensional space, the physical solution, integrated
inward from $q\propto e^{-\Omega\eta}/\eta$ at a large radius $\eta_{\max}$, and the pure-gauge solution. A normalisable
mode exists when a combination of the two satisfies both junction conditions,
\begin{equation}
\begin{split}
\mathcal{D}(\Omega)=e^{\Omega\eta_{\max}}\Big[&\big(J^C_{\psi_0}p_0+J^C_{\psi_0'}p_1\big)J^\phi_\zeta\\
&-\big(J^\phi_{\psi_0}p_0+J^\phi_{\psi_0'}p_1\big)J^C_\zeta\Big]=0 ,
\end{split}
\label{eq:det}
\end{equation}
where $(p_0,p_1)=(\psi,\psi')|_{0^+}$ for the physical solution and $J^X_y$ is the coefficient of $y$ in
Eq.~\eqref{eq:throatbc}. $\mathcal D$ is analytic and real on the real axis, where we locate roots from its sign changes
on $10^{-3}\leq\Omega\eta_0\leq8$ (DOP853, relative tolerance $10^{-11}$, decaying solution started at
$\eta_{\max}=\max(3,25/\Omega)\,\eta_0$, backgrounds tabulated to $\eta=800\,\eta_0$). Complex roots are searched on a grid
($0.02\leq{\rm Re}\,\Omega\eta_0\leq1$, $0.03\leq{\rm Im}\,\Omega\eta_0\leq1$ for $F=\alpha\phi^2$; $0.02$--$1.6$ for the
dilatonic wormholes), refined by Newton's method to $|\mathcal D|\approx10^{-10}$, and counted with the argument principle
(Sec.~\ref{sec:res-moving}); a grid can miss a root, which we keep in mind where we report the absence of modes. The
reduced coefficients share a factor vanishing as $\eta^4$ at the throat, so every throat quantity is evaluated at
$\eta=\epsilon$, $2\epsilon$, $4\epsilon$ ($\epsilon=10^{-8}\eta_0$, background integrated from $10^{-10}\eta_0$ with the
throat series) and extrapolated, $f(0)=[8f(\epsilon)-6f(2\epsilon)+f(4\epsilon)]/3$, which reproduces the analytic
tension $\lambda_1$ to $10^{-8}$ (further dependence in Table~\ref{tab:conv}).

In the time domain we evolve Eq.~\eqref{eq:psimaster} on $0\leq\eta\leq L$ with fourth-order finite differences on $N+1$
points and fourth-order Runge--Kutta at Courant number $0.4\sqrt{\min q_\sigma^\psi}$, with the coefficients extrapolated to
$\eta=0$. There $\psi_0(t)$ and $\zeta(t)$ obey Eqs.~\eqref{eq:throatbc} with $\Omega^2\to\partial_t^2$, solved for
$(\ddot\psi_0,\ddot\zeta)$ by inverting the regular $2\times2$ matrix $M$ of second-derivative coefficients; at $\eta=L$
we impose $\partial_t(\eta^2\psi)+\partial_\eta(\eta^2\psi)/\sqrt{q_\sigma^\psi}=0$. A Gaussian pulse in $\psi$ (centre
$6\eta_0$, width $\eta_0$, $\dot\psi=\zeta=\dot\zeta=0$) is evolved to $T=90\,\eta_0$ with $L=40\,\eta_0$, and the rate
is fitted to $\ln|\psi(t,0)|$ for $t>60\,\eta_0$; $\psi(t,3\eta_0)$ and $\zeta$ give the same rate. Since the evolution
excites every mode present, it checks that the frequency-domain search has not missed a faster mode.
\section{Results}
\label{sec:results}

\subsection{Wormholes with $F=\alpha\phi^2$}
\label{sec:res-quad}
The wormholes with quadratic coupling have no counterpart in the dilatonic family, and their stability has not been
studied before. We consider two shells, both with $\lambda_1$ and $\mu(\phi)$ fixed by Eq.~\eqref{eq:shellconst} and
exponential $\mu$ unless stated otherwise: the shell with $\lambda_0=\lambda_1$, the dust example of
Ref.~\cite{Antoniou:2019awm}, and a shell of tension and dust alone, $\lambda_0=0$.

\begin{figure*}[t]
\centering
\includegraphics[width=\textwidth]{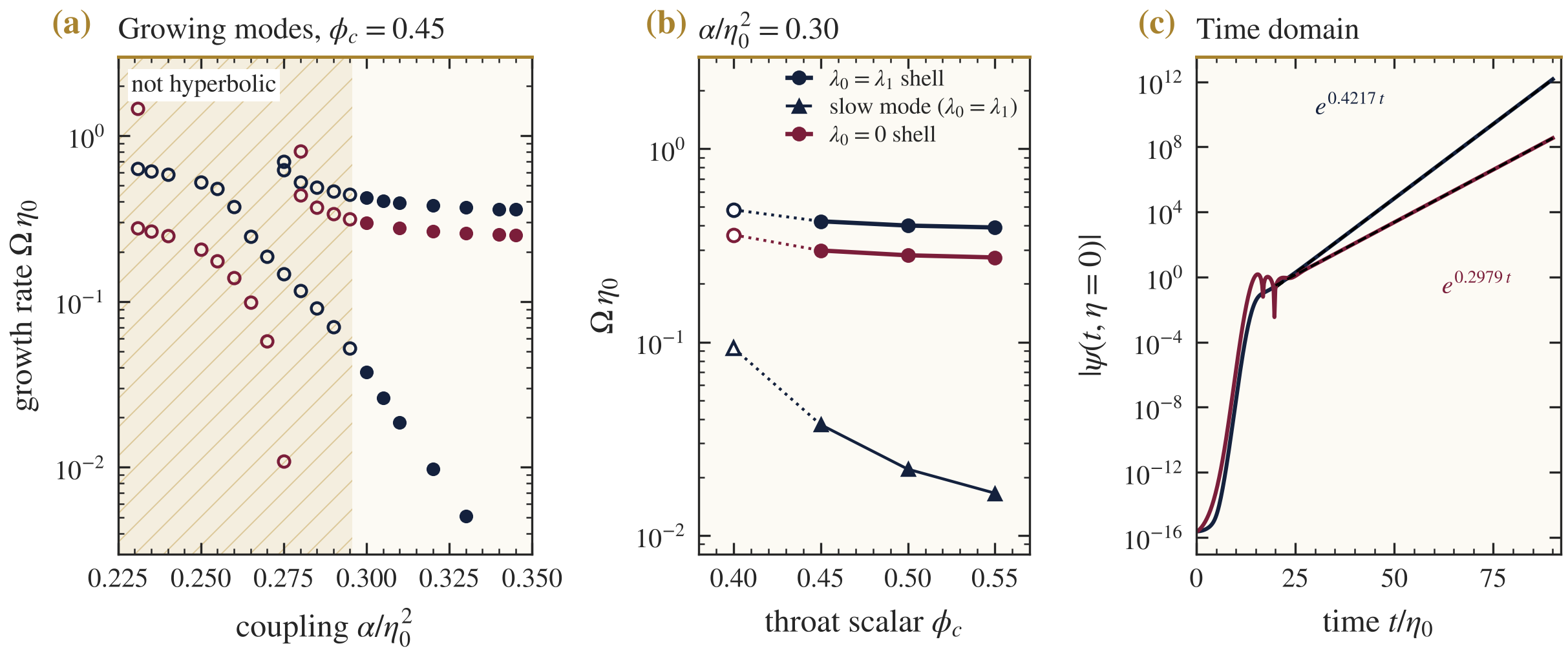}
\caption{Radial instability of the wormholes with $F=\alpha\phi^2$. Navy: $\lambda_0=\lambda_1$ shell;
burgundy: shell without curvature term ($\lambda_0=0$). Growth rates are on a logarithmic scale. (a) Real growth rates at
$\phi_c=0.45$ against the coupling; the lower navy branch that falls towards zero is the slow, shell-dominated mode of the
$\lambda_0=\lambda_1$ shell. Filled circles: hyperbolic region. Open circles and hatched band (the same shading as in Fig.~\ref{fig:hyp}): $q^\psi_\sigma<0$ in a layer at or near the throat, where the
initial-value problem is ill posed and the roots form an unbounded ladder (only the lowest are shown).
(b) Growth rates at $\alpha/\eta_0^2=0.30$ against the throat value of the scalar: dominant modes (circles) and the slow
mode of the $\lambda_0=\lambda_1$ shell (triangles); open symbols: not hyperbolic (the further root at $\Omega\eta_0\approx4.36$ for $\phi_c=0.40$ is not shown). (c) Throat value of $\psi$ from the time evolution (solid), with $e^{\Omega t}$ for the
frequency-domain $\Omega$ (dashed), amplitude fitted at late times.}
\label{fig:rates}
\end{figure*}

Where the problem is hyperbolic, $\alpha/\eta_0^2\geq0.30$ at $\phi_c=0.45$, each shell has a growing mode at every coupling
[Fig.~\ref{fig:rates}(a)]: $\Omega\eta_0$ falls from $0.4217$ at $\alpha/\eta_0^2=0.30$ to $0.3586$ at $0.345$ for
$\lambda_0=\lambda_1$, and from $0.2979$ to $0.2512$ for $\lambda_0=0$. The growth time, $1/\Omega\approx2.4$--$4\,\eta_0$, is of
the order of the throat size, $R_{\rm th}\approx1.7\,\eta_0$, as for wormholes supported by phantom
fields~\cite{Shinkai:2002gv,Gonzalez:2008wd}, and the rates stay finite towards the end of the family, where the shell
constants grow without bound ($\mu_0\approx3\times10^3$ at $0.345$). The $\lambda_0=\lambda_1$ shell also has a slow mode,
$\Omega\eta_0=0.0374$, $0.0220$ and $0.0165$ for $\phi_c=0.45$, $0.50$ and $0.55$ ($0.093$ at the non-hyperbolic
$\phi_c=0.40$), which continues the ladder of the non-hyperbolic region and falls with the coupling ($0.0263$, $0.0186$,
$0.0098$, $0.0051$ at $\alpha/\eta_0^2=0.305$, $0.31$, $0.32$, $0.33$) while staying real and positive. Apart from these, the
real axis has no root up to $\Omega\eta_0=8$ on the three hyperbolic backgrounds; at $\phi_c=0.40$ both shells have a further
root at $\Omega\eta_0\approx4.36$, a member of the ladder. Below $\alpha/\eta_0^2\approx0.29$--$0.30$ the roots form the
unbounded ladder of Sec.~\ref{sec:hyp} and are shown only to mark where the hyperbolic results end. At
$\alpha/\eta_0^2=0.30$ the dominant rates vary by less than $10\%$ with $\phi_c$ [Fig.~\ref{fig:rates}(b);
$\lambda_0=\lambda_1$: $0.4217$, $0.4007$, $0.3917$; $\lambda_0=0$: $0.2979$, $0.2812$, $0.2740$ for $\phi_c=0.45$--$0.55$], and
the $\lambda_0=\lambda_1$ shell is faster by a factor of about $1.4$.

\begin{figure}[t]
\centering
\includegraphics[width=\columnwidth]{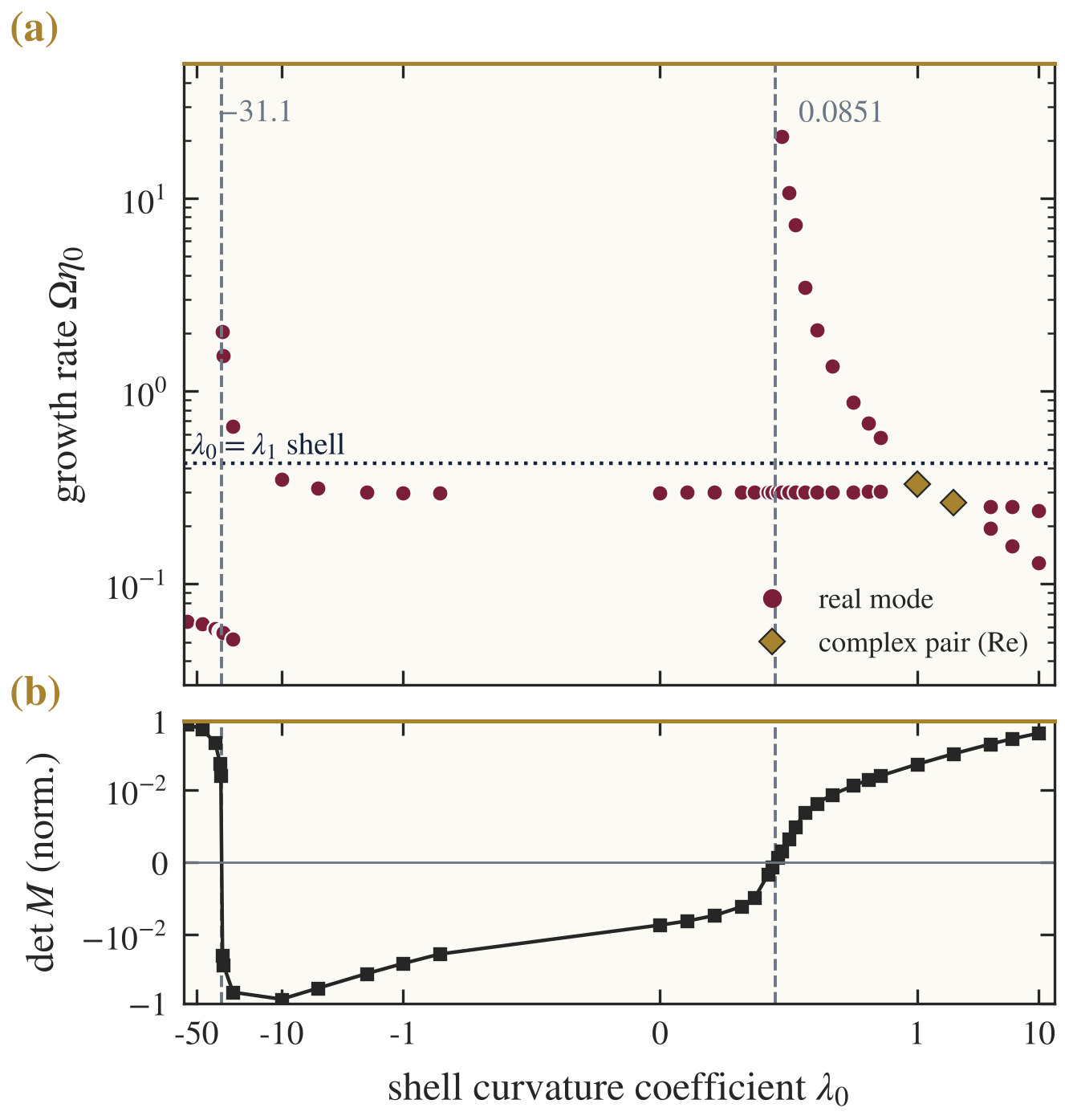}
\caption{Growing modes of the wormhole with $F=\alpha\phi^2$, $\alpha/\eta_0^2=0.30$, $\phi_c=0.45$, as the curvature
coefficient $\lambda_0$ of the shell is varied at fixed tension $\lambda_1=-16.48$ (linear $\mu$), with the throat
conditions imposed at $\eta=0$. (a) Growth rates: circles, real modes; diamonds, real parts of complex pairs (imaginary
parts $0.0305$ and $0.0416$ at $\lambda_0=1$ and $2$). Dotted line: the rate of the $\lambda_0=\lambda_1$ shell. (b) Determinant
of the $\Omega^2$ matrix of the throat conditions, normalised by the sum of the moduli of its two products. At its zeros,
$\lambda_0=0.0851$ and $-31.1$ (dashed lines), the throat equations lose their second-order character, and as $\lambda_0$
decreases towards either zero a real mode comes in from infinite frequency. The horizontal axis, and the vertical axis of
(b), are symmetric-logarithmic: linear near zero and logarithmic away from it.}
\label{fig:lam0}
\end{figure}

The rate depends only weakly on the matter content of the shell: a linear instead of an exponential $\mu(\phi)$ changes
$\Omega\eta_0$ by $6\times10^{-6}$ ($\lambda_0=\lambda_1$) and at most $1.1\times10^{-4}$ ($\lambda_0=0$) (Table~\ref{tab:conv}). It
depends strongly on the curvature coefficient, which we vary at fixed tension on the background with $\phi_c=0.45$
(Fig.~\ref{fig:lam0}); all these shells satisfy the static junction conditions, with only $\mu_0$ and $\mu_1$ changing.
Writing the throat conditions~\eqref{eq:throatbc} for the throat displacement and the throat value of the scalar
perturbation, and eliminating the derivative of the lapse with the bulk equations, the $\Omega^2$ terms come only from
Eq.~\eqref{eq:accel} and the shell inertia in Eq.~\eqref{eq:shellvar}, and form a $2\times2$ matrix $M$ whose determinant is
a nonzero background factor times
\begin{equation}
\begin{gathered}
8F_\phi(\phi_c)-\frac{2\lambda_0\left(R_{\rm th}^2-F(\phi_c)\right)}{u}-\lambda_0^2R_{\rm th}^2F_\phi(\phi_c),\\
u=\phi_1e^{-f_1(0)/2},
\end{gathered}
\label{eq:detM}
\end{equation}
where $u$ is the derivative of the scalar with respect to proper distance at $0^+$. It vanishes at $\lambda_0=0.0851$ and
$-31.1$ on this background ($0.153$ and $-20.1$, $0.057$ and $-43.0$, $0.044$ and $-53.6$ for $\phi_c=0.40$, $0.50$ and
$0.55$), in agreement with the numerical determinant [Fig.~\ref{fig:lam0}(b)], which in the normalisation of
Table~\ref{tab:throatcoef} is $d_4=\det(u_2,v_2)$. At $\lambda_0=0$ it reduces to $8F_\phi(\phi_c)\neq0$, so the shell of
tension and dust is never degenerate. On the dilatonic wormholes ($F_\phi<0$, $u<0$) the zeros are $\lambda_0=0.0052$ and
$-391$, $0.0013$ and $-1575$, $0.027$ and $-75.2$, $0.073$ and $-27.6$ for $f_0=1.001$, $1.0001$, $1.094$ and $3.39$; the
$\lambda_0=\lambda_1$ shells there ($\lambda_0=-199.9$, $-798.2$, $-133.6$, $-339.4$) lie between the zeros on the first two and
below the negative zero on the last two. At a zero the shell has no inertia in one combination of its degrees of freedom,
and as $\lambda_0$ decreases towards it a real mode enters from infinite frequency: $\Omega\eta_0=20.9$, $7.31$, $2.08$,
$1.36$ and $0.574$ at $\lambda_0=0.09$, $0.10$, $0.15$, $0.20$ and $0.50$, and $2.04$, $1.52$ and $0.655$ at $-30.5$, $-30$
and $-25$ (real-axis scans to $\Omega\eta_0=60$). The spectrum is bounded on any closed interval of $\lambda_0$ that excludes
the two zeros. For $-10\le\lambda_0\le0.085$ there is one real mode, $\Omega\eta_0=0.297$--$0.350$; above $0.085$ the fast branch
joins it ($0.303$ and $0.574$ at $\lambda_0=0.5$); at $\lambda_0=1$ and $2$ the two have merged into a growing oscillation,
$\Omega\eta_0=0.3284\pm0.0305\,i$ and $0.2646\pm0.0416\,i$; at $\lambda_0=4$, $6$ and $10$ they are real again ($0.194$ and
$0.252$, $0.158$ and $0.251$, $0.129$ and $0.240$); and below $-31.1$ only a slow mode remains, $0.057$--$0.064$ for
$-60\leq\lambda_0\leq-32$. Every $\lambda_0$ from $-60$ to $10$ leaves a growing mode, and the $\lambda_0=\lambda_1$ shell
($\lambda_0=-16.48$) is not the fastest, since shells just above either zero grow arbitrarily fast.

\begin{figure*}[t]
\centering
\includegraphics[width=\textwidth]{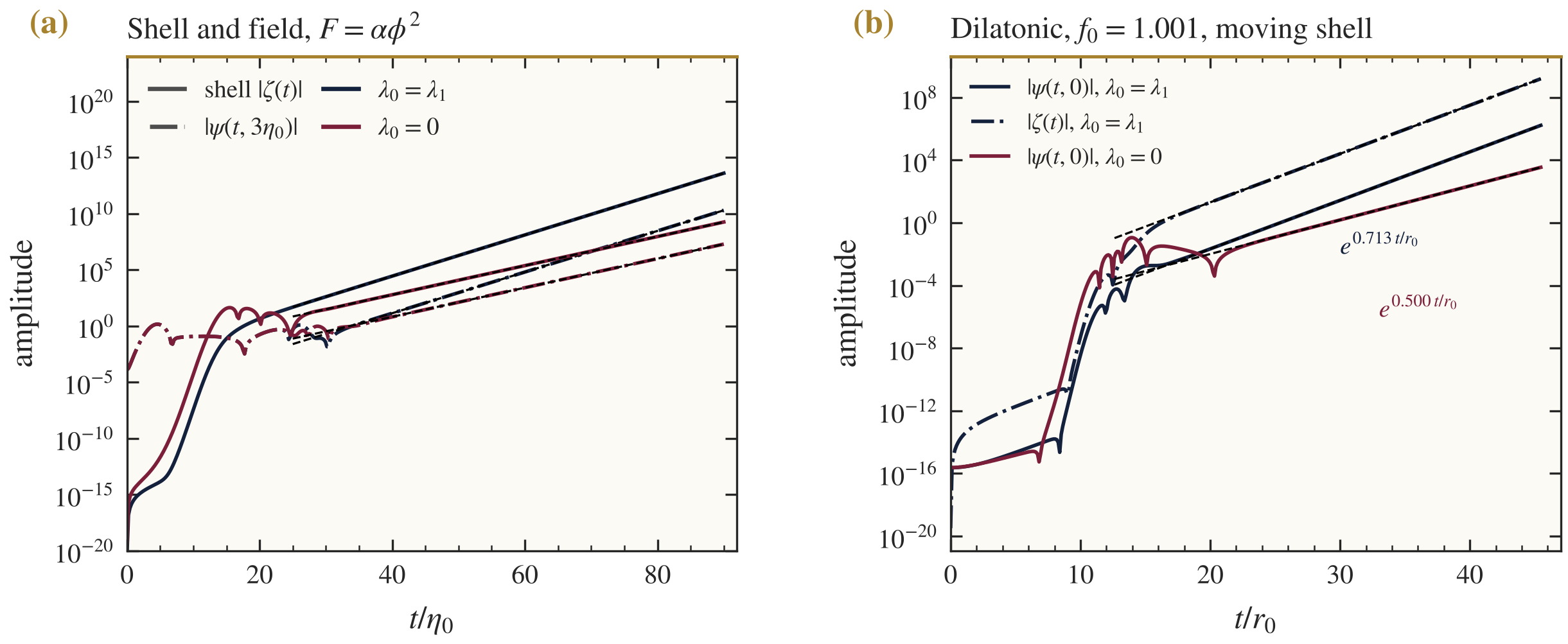}
\caption{Time evolution of radial perturbations with a dynamical shell. (a) $F=\alpha\phi^2$, $\alpha/\eta_0^2=0.30$,
$\phi_c=0.45$: shell displacement $|\zeta(t)|$ (solid) and $|\psi|$ at $\eta=3\eta_0$ (dash-dotted) for the $\lambda_0=\lambda_1$
shell (navy) and the $\lambda_0=0$ shell (burgundy). (b) Dilatonic wormhole on the stable side of the boundary of
Ref.~\cite{Kanti:2011yv} ($\alpha/r_0^2=0.0118$, $f_0=1.001$) with a moving shell: $|\psi|$ at the throat and
$|\zeta|$ for the $\lambda_0=\lambda_1$ shell (navy), and $|\psi|$ at the throat for the $\lambda_0=0$ shell (burgundy;
$N=8000$, late-time rate $\Omega r_0=0.50013$ against $0.50012$ in the frequency domain). Dashed lines: $e^{\Omega t}$ with the frequency-domain $\Omega$, amplitude fitted at late times.}
\label{fig:td}
\end{figure*}

In the time domain, after the pulse reaches the throat, $\psi$ at the throat, $\psi$ at $\eta=3\eta_0$ and the shell
displacement all grow as $e^{\Omega t}$ with the same $\Omega$ [Figs.~\ref{fig:rates}(c) and~\ref{fig:td}(a)]. The late-time
rate converges with the grid (Table~\ref{tab:tdconv}), the differences between successive grids falling by $15$--$25$, and
at $h=0.005\,\eta_0$ agrees with the frequency-domain roots $0.421739$ and $0.297893$ to $1\times10^{-6}$ and $4\times10^{-6}$;
since generic data excite every mode, no faster mode was missed. Table~\ref{tab:conv} shows that the roots do not change
when $\eta_{\max}$ is doubled, and that conditions imposed at an offset $\eta_*$ from the throat have an error linear in
$\eta_*$ whose extrapolation reproduces the $\eta=0$ value to $3\times10^{-7}$. The growing mode is concentrated at the throat
[Fig.~\ref{fig:master}(c)]: its maximum is at $\eta\approx0.12\,\eta_0$ ($\lambda_0=\lambda_1$) and $0.20\,\eta_0$ ($\lambda_0=0$), it
falls below a tenth of the maximum beyond $1.4$ and $2.0\,\eta_0$, and at the throat $\psi$ is $0.85$ and $0.67$ of its
maximum. The throat area, $c(0)=-\psi(0)/\phi_1$, therefore takes full part in the instability, which is why freezing it
changes the spectrum so strongly.

\begin{table}[t]
\centering
\caption{Late-time growth rate of the time evolution, fitted for $t>60$, against the grid spacing $h=L/N$
($L=40$). Upper rows: $F=\alpha\phi^2$, $\alpha/\eta_0^2=0.30$, $\phi_c=0.45$, exponential $\mu$, rates $\Omega\eta_0$;
lower rows: dilatonic wormhole with $f_0=1.001$, linear $\mu$, rates $\Omega r_0$. Last row: frequency domain.
Throat coefficients at $\eta=0$ in both.}
\label{tab:tdconv}
\begin{tabular}{lcccc}
\hline
 & \multicolumn{2}{c}{$\alpha\phi^2$, $\phi_c=0.45$} & \multicolumn{2}{c}{dilatonic, $f_0=1.001$}\\
$h$ & $\lambda_0=\lambda_1$ & $\lambda_0=0$ & $\lambda_0=\lambda_1$ & $\lambda_0=0$\\
\hline
$0.04$ & 0.421698 & 0.297778 & -- & --\\
$0.02$ & 0.421736 & 0.297885 & 0.71336 & 0.50013\\
$0.01$ & 0.421738 & 0.297889 & 0.71319 & 0.50012\\
$0.005$ & 0.421738 & 0.297889 & 0.71308 & 0.50013\\
frequency domain & 0.421739 & 0.297893 & 0.71304 & 0.50012\\
\hline
\end{tabular}
\end{table}

\begin{table}[t]
\centering
\caption{Growth rate $\Omega\eta_0$ at $\alpha/\eta_0^2=0.30$, $\phi_c=0.45$ under changes of the point $\eta_*$ at which
the throat conditions are imposed, the outer starting point $\eta_{\max}$ of the decaying solution, and the rest-mass
function $\mu(\phi)$ of the shell. All rows except the last two use linear $\mu$.}
\label{tab:conv}
\begin{tabular}{lcc}
\hline
 & $\lambda_0=\lambda_1$ & $\lambda_0=0$\\
\hline
$\eta=0$ (extrapolated), $\eta_{\max}=40$ & 0.4217450 & 0.2980078\\
$\eta=0$ (extrapolated), $\eta_{\max}=80$ & 0.4217450 & 0.2980078\\
$\eta_*=2.5\times10^{-5}$ & 0.4217369 & 0.2980038\\
$\eta_*=10^{-4}$ & 0.4217133 & 0.2979924\\
$\eta_*=10^{-3}$ & 0.4214315 & 0.2978568\\
$\eta_*=10^{-2}$ & 0.4187230 & 0.2965550\\
$\mu$ exponential, $\eta=0$ & 0.4217391 & 0.2978935\\
time evolution, $h=0.005$ & 0.421738 & 0.297889\\
\hline
\end{tabular}
\end{table}

\subsection{Dilatonic wormholes with a fixed throat}
\label{sec:res-bench}
\begin{figure*}[t]
\centering
\includegraphics[width=\textwidth]{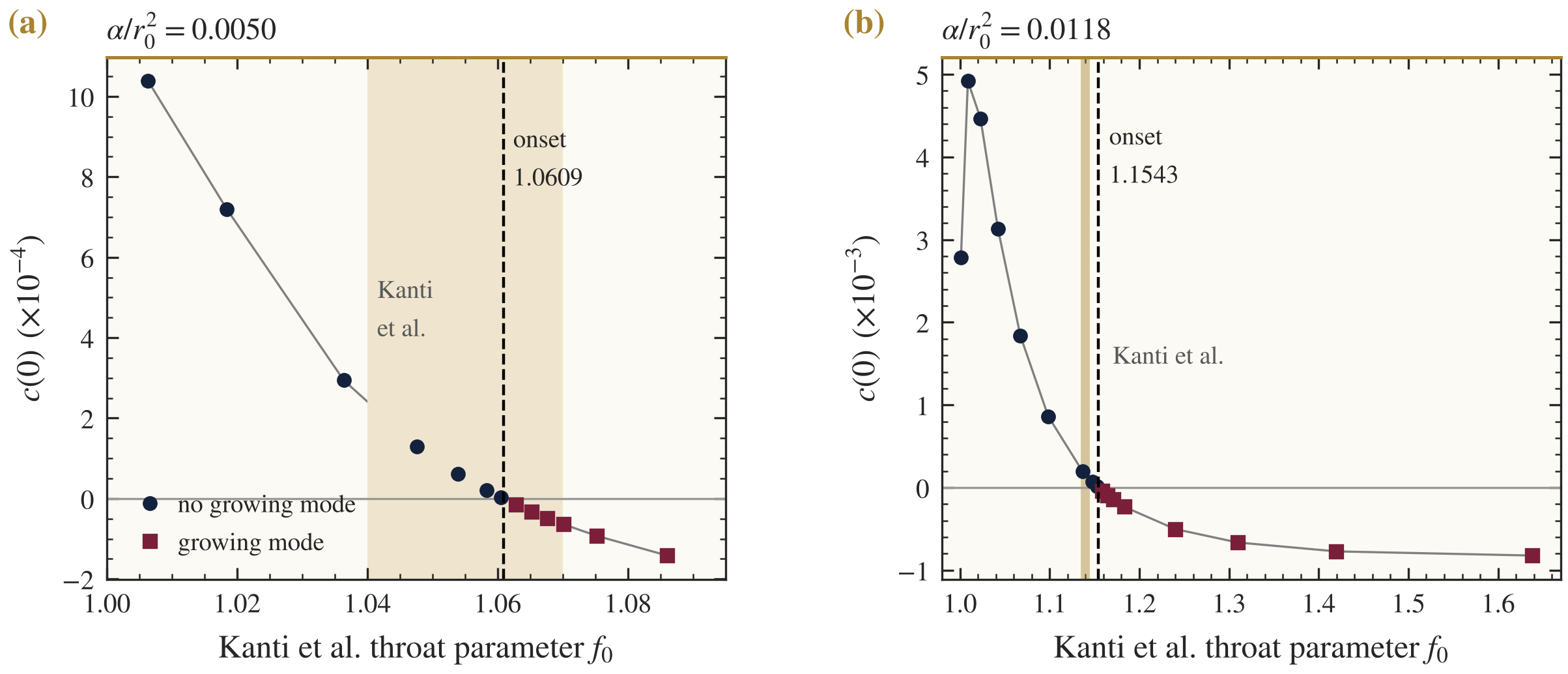}
\caption{Fixed-throat benchmark for the dilatonic wormholes, at fixed $\alpha/r_0^2=0.0050$ (a) and $0.0118$ (b). $c(0)$
is the throat value of the decaying solution in the limit $\Omega\to0$ (extrapolated from $\Omega\eta_0=0.004$--$0.016$);
its sign change marks the onset of a growing mode (dashed). Only the sign of $c(0)$ is used: its magnitude depends on
the normalisation of the decaying solution, which is fixed at the outer starting point along each sequence. Onsets: $f_0=1.0609$ and $1.1543$. Shaded band (a) and gold line (b): the stability boundary read
by eye from Fig.~10(a) of Ref.~\cite{Kanti:2011yv}, between $f_0\approx1.04$ and $1.07$ for $\alpha$ between $0.002$ and $0.010$
(a) and near $1.14$ for $\alpha/r_0^2\approx0.012$ (b).}
\label{fig:bench}
\end{figure*}

With the throat held fixed, $\psi(0)=0$, and the junction conditions dropped, our equations should reproduce
Ref.~\cite{Kanti:2011yv}. Since that reference gives its boundary at fixed $\alpha/r_0^2$, we follow two families,
$\alpha/r_0^2=0.0050$ and $0.0118$, adjusting $\alpha$ at each $\phi_1$. A growing mode appears through $\Omega=0$, so the
boundary is where the decaying zero-frequency solution has $c(0)=0$; the reduced system has a regular limit $\Omega\to0$,
and we extrapolate $c(0)$ quadratically from $\Omega\eta_0=0.004$, $0.008$ and $0.016$. It changes sign once
(Fig.~\ref{fig:bench}), at $f_0=1.0609$ ($\alpha/r_0^2=0.0050$) and $1.1543$ ($0.0118$), and beyond it a real growing mode
exists whose squared rate extrapolates to zero at $1.0610$ and $1.1548$; we quote the onsets as $f_0=1.0610\pm0.0003$ and
$1.1546\pm0.0005$. Kanti et al.\ place the boundary between $f_0\approx1.04$ and $1.07$ for couplings $0.002$--$0.010$ and
near $1.14$ for $\alpha/r_0^2\approx0.012$, read by eye from their Fig.~10(a)~\cite{Kanti:2011yv}, so the agreement is good to
about $0.01$--$0.02$ in $f_0$. On the $0.0118$ family the wormhole with $f_0=1.001$ is stable with a fixed throat (as is the
one with $f_0=1.0001$, at $\alpha/r_0^2=0.0115$), and those beyond the onset grow with $\Omega r_0=0.046$, $0.12$, $0.20$ and
$0.35$ at $f_0=1.159$, $1.183$, $1.240$ and $1.638$; on the $0.005$ family we find $\sigma^2r_0^2=-0.037$ at $f_0=1.094$ and
$-0.21$ at $3.39$. The fixed-throat spectrum is bounded: multiplying Eq.~\eqref{eq:psimaster} by $P\bar\psi$, with
$P=\exp\int A_1\,\dd\eta$, and integrating by parts gives
\begin{equation}
\Omega^2\int_0^\infty P\,q_\sigma^\psi|\psi|^2\,\dd\eta=\int_0^\infty P\left(A_0|\psi|^2-|\psi'|^2\right)\dd\eta .
\label{eq:bound}
\end{equation}
so where $q_\sigma^\psi>0$ a growing mode is real with $\Omega^2\le\sup_\eta(A_0/q_\sigma^\psi)$. On the four dilatonic wormholes
$q_\sigma^\psi\geq1.14$ and $\sup r_0^2A_0/q_\sigma^\psi=0.258$, $0.258$, $0.252$ and $0.252$ ($f_0=1.001$, $1.0001$, $1.094$, $3.39$),
attained within $0.03\,\eta_0$ of the throat, so every fixed-throat mode has $\Omega r_0\le0.51$, and the real-axis scans up to
that value find exactly the modes quoted. The benchmark thus confirms the backgrounds, the perturbation equations and the
identification $\psi(0)=0\Leftrightarrow c(0)=0$.

\subsection{Dilatonic wormholes with a moving throat}
\label{sec:res-moving}
Once the shell moves, every dilatonic wormhole has a growing mode, including the two that are stable with a fixed throat
(Table~\ref{tab:moving}). For the $\lambda_0=\lambda_1$ shell the rate on the stable side is $\Omega r_0=0.7130$ and $0.7117$,
almost independent of $f_0$, as expected of a mode of the coupled shell--bulk system that is absent when the throat is
frozen (we have not tracked it across the boundary); the time evolution on $f_0=1.001$ gives $0.7131$ [Fig.~\ref{fig:td}(b)].
On the unstable side the moving shell changes the spectrum: $f_0=1.094$ and $1.183$ have a growing oscillation,
$\Omega r_0=0.1709\pm0.3398\,i$ and $0.1800\pm0.4278\,i$, located by counting zeros with the argument principle and Newton
iteration on $\mathcal D$, and $f_0=3.39$ has two real modes, $0.054$ and $0.458$. The shell of tension and dust has a single
real root on each wormhole, $\Omega r_0=0.5001$, $0.5000$, $0.5005$, $0.5004$ and $0.5021$ for $f_0=1.001$, $1.0001$, $1.094$,
$3.39$ and $1.183$, and no other up to $\Omega r_0=16$.

\begin{table*}[t]
\centering
\caption{Single-condition estimates with the bulk perturbation removed, $\psi\equiv0$ (not frequencies of a mode; see text):
$\Omega_C$ from the area junction and $\Omega_\phi$ from the scalar junction (equivalently, a moving shell on a throat of
fixed area), in units of $1/r_0$, compared with the growth rate $\Omega r_0$ of the coupled system. Positive entries are
growth rates ($\Omega^2>0$); negative entries are $-|\Omega|r_0$ for $\Omega^2<0$ (oscillation). Last column: the bulk
ratio $r_0^2A_0/q_\sigma^\psi$ at $\eta=0$. Quadratic coupling at $\alpha/\eta_0^2=0.30$ (exponential $\mu$; $\phi_c=0.40$ is not
hyperbolic); dilatonic wormholes with linear $\mu$. The labels $f_0=1.001$ and $1.0001$ are rounded: $f_0-1=1.022\times10^{-3}$ and
$6.29\times10^{-5}$.}
\label{tab:frozen}
\begin{tabular}{lccccccc}
\hline
 & \multicolumn{3}{c}{$\lambda_0=0$} & \multicolumn{3}{c}{$\lambda_0=\lambda_1$} & \\
background & $\Omega r_0$ & $\Omega_Cr_0$ & $\Omega_\phi r_0$ & $\Omega r_0$ & $\Omega_Cr_0$ & $\Omega_\phi r_0$ & $r_0^2A_0/q^\psi_\sigma$\\
\hline
$\alpha\phi^2$, $\phi_c=0.40$ & 0.5785 & 0.5197 & 0.3287 & 0.7798 & $-1.571$ & 0.4638 & 1.110\\
$\alpha\phi^2$, $\phi_c=0.45$ & 0.5178 & 0.5061 & 0.4459 & 0.7331 & $-2.488$ & 0.4854 & 1.486\\
$\alpha\phi^2$, $\phi_c=0.50$ & 0.5067 & 0.5014 & 0.4755 & 0.7220 & $-3.665$ & 0.4920 & 2.197\\
$\alpha\phi^2$, $\phi_c=0.55$ & 0.5025 & 0.4988 & 0.4849 & 0.7181 & $-4.944$ & 0.4938 & 5.403\\
dilatonic, $f_0=1.001$ & 0.5001 & 0.5001 & 0.4946 & 0.7130 & $-5.001$ & 0.4951 & 0.258\\
dilatonic, $f_0=1.0001$ & 0.5000 & 0.5000 & 0.4997 & 0.7117 & $-20.00$ & 0.4997 & 0.258\\
dilatonic, $f_0=1.094$ & 0.5005 & 0.5016 & $-0.349$ & $0.171\pm0.340i$ & $-0.315$ & $-0.331$ & 0.252\\
dilatonic, $f_0=3.39$ & 0.5004 & 0.5024 & $-0.496$ & 0.054, 0.458 & $-0.103$ & $-0.481$ & 0.252\\
\hline
\end{tabular}
\end{table*}

\begin{table}[tb]
\centering
\caption{Dilatonic wormholes, $F=\alpha e^{-\phi}$: growth rates $\Omega r_0$ with the throat fixed (Kanti's
condition) and with a moving shell. ``stable'': no fixed-throat growing mode; by Eq.~\eqref{eq:bound} any such mode is real with $\Omega r_0\le0.51$. The
wormholes with $f_0=1.001$ and $1.183$ lie on the family $\alpha/r_0^2=0.0118$ of Fig.~\ref{fig:bench}(b), on the two sides
of its onset.}
\label{tab:moving}
\begin{tabular}{ccccc}
\hline
$\alpha/r_0^2$ & $f_0$ & fixed throat & $\lambda_0=\lambda_1$ & $\lambda_0=0$\\
\hline
0.0118 & 1.001 & stable & 0.7130 & 0.5001\\
0.0115 & 1.0001 & stable & 0.7117 & 0.5000\\
0.0118 & 1.183 & $\sigma^2r_0^2=-0.0153$ & $0.180\pm0.428\,i$ & 0.5021\\
0.0052 & 1.094 & $\sigma^2r_0^2=-0.037$ & $0.171\pm0.340\,i$ & 0.5005\\
0.0051 & 3.39 & $\sigma^2r_0^2=-0.21$ & 0.054, 0.458 & 0.5004\\
\hline
\end{tabular}
\end{table}

At high frequency $\psi_0'/\psi_0=-\Omega\sqrt{Q(0)}-\tfrac12A_1(0)-Q'(0)/[4Q(0)]+\mathcal O(\Omega^{-1})$, with
$Q\equiv q^\psi_\sigma$ ($q_\sigma$ itself vanishes at the throat), so the two conditions~\eqref{eq:throatbc}, ordered $(C,\phi)$,
give $\mathcal D_{\rm red}=d_4\Omega^4+d_3\Omega^3+\mathcal O(\Omega^2)$ with $d_4=\det(u_2,v_2)$ and
$d_3=-\sqrt{Q(0)}\det(b,v_2)$, and a large real root can only lie near $\Omega\simeq-d_3/d_4$, a ratio independent of how the
conditions are combined. It is $-0.013$ ($\lambda_0=\lambda_1$) and $-1.16$ ($\lambda_0=0$) in units of $1/\eta_0$ on the benchmark;
on the dilatonic wormholes $-d_3r_0/d_4=-183$, $-153$, $-490$, $-84$ ($\lambda_0=0$) and $-0.0098$, $-0.0005$, $0.13$, $0.0016$
($\lambda_0=\lambda_1$), negative or far too small for the expansion, so neither shell has a large positive real root. These
throat quantities must be taken at $\eta=0$ itself, since the dilatonic backgrounds vary on a scale of $10^{-5}\eta_0$ there.
The time evolution converges to the frequency-domain rate for $\lambda_0=0$ on $f_0=1.001$ ($0.50013$, $0.50012$, $0.50013$ at
$N=2000$, $4000$, $8000$; Table~\ref{tab:tdconv}); for $\lambda_0=\lambda_1$ it gives $0.71336$, $0.71319$ and $0.71308$, within
$4\times10^{-5}$ of $0.71304$ but converging slowly, presumably because the uniform grid does not resolve that near-throat
structure. Complex zeros are counted along the rectangle $0.01\le{\rm Re}\,\Omega\eta_0\le2$, $|{\rm Im}\,\Omega\eta_0|\le2$, with the
decaying solution started at $\eta=30\eta_0$ as $\psi\propto e^{-\Omega\eta}/\eta$ and the step halved wherever the phase
changes by more than $\pi/4$.

\begin{figure*}[t]
\centering
\includegraphics[width=\textwidth]{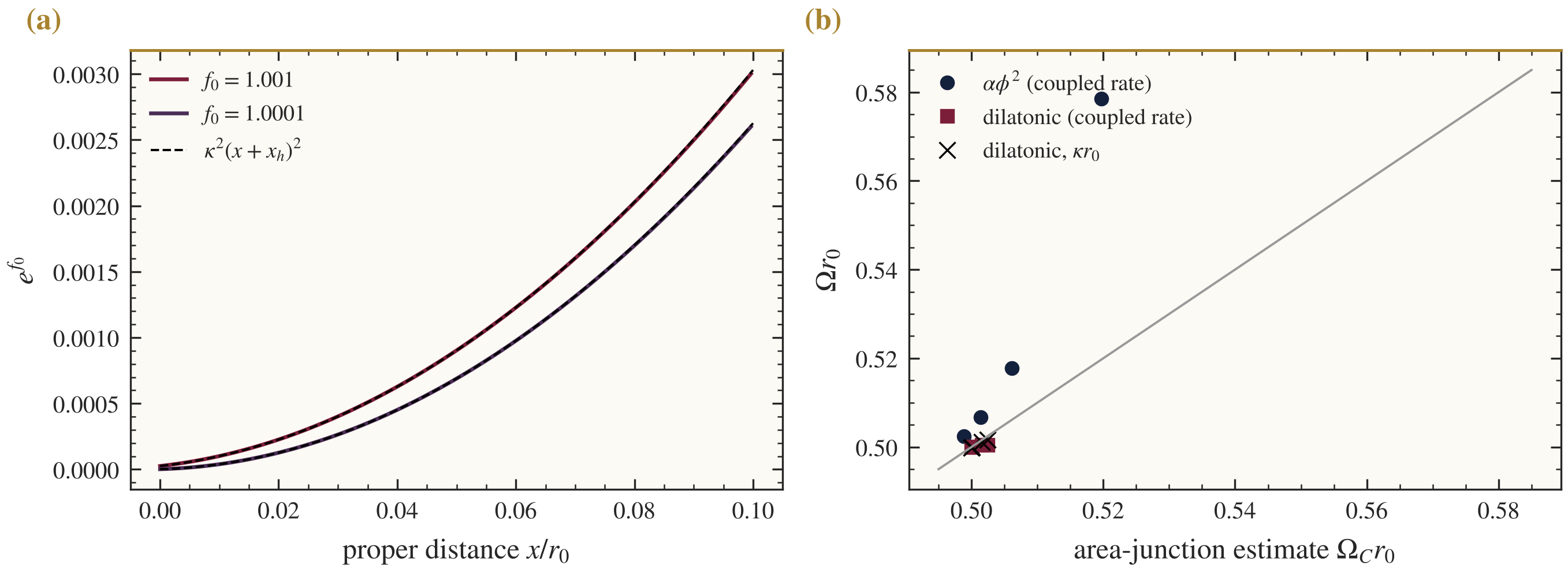}
\caption{Near-throat redshift and the $\lambda_0=0$ rate. (a) $e^{f_0}$ against proper distance $x$ from the throat on the
dilatonic wormholes with $f_0=1.001$ and $1.0001$ (solid), with the fit $\kappa^2(x+x_h)^2$ for $x\le0.05r_0$ (dashed). (b)
Coupled growth rate of the $\lambda_0=0$ shell against the area-junction estimate $\Omega_Cr_0$, a single-condition
estimate (see text), for the four quadratic (circles) and four dilatonic (squares) backgrounds; crosses, $\kappa r_0$ from
the fit in (a) for the dilatonic wormholes. Grey line: equality.}
\label{fig:nearthroat}
\end{figure*}

To see which part of the system sets the rate, we evaluate each throat condition separately with $\psi\equiv0$, where
it reads $(v_0+v_2\Omega^2)\zeta=0$ and defines $\Omega_C^2=-v_0/v_2$ from the area junction and $\Omega_\phi^2$ from the scalar
junction (Table~\ref{tab:frozen}). These are single-condition estimates, not modes: keeping both junctions with $\psi\equiv0$
would require $v^C_0v^\phi_2-v^\phi_0v^C_2=0$, which does not hold, since a displaced shell samples a different scalar value;
$\Omega_\phi$ is the rate of a moving shell on a throat of fixed area, $c(0)=0$. For the $\lambda_0=0$ shell the coupled rate
follows $\Omega_C$ to $2\times10^{-3}$ on the dilatonic wormholes and $0.7$--$2.3\%$ on the hyperbolic quadratic ones. With the
area held fixed, $\Omega_\phi r_0=0.4946$ and $0.4997$ on the two stable-side wormholes, so what destabilises them is the
displacement of the shell, not the release of the throat area. The $\lambda_0=\lambda_1$ mode is close to neither estimate
($\Omega_C^2<0$, $\Omega_\phi r_0\approx0.49$ against $0.71$--$0.73$). The comparison of Secs.~\ref{sec:res-bench}
and~\ref{sec:res-moving} changes two things together, the condition $\psi(0)=0$ and the junction conditions of a specific
shell. Because $\bar C'(0)=0$, a rigid displacement changes only the redshift on the shell, and $\Omega_C$ depends on the
background alone; numerically $\Omega_C^2=-\tfrac12e^{f_0-f_1}f_0''$ at $\eta=0$ to $3\times10^{-3}$ on all eight backgrounds
($10^{-6}$ nearest the black-hole limit), which we use as an approximation. If $e^{f_0}=\kappa^2(x+x_h)^2$ in the proper distance
$x$ from the throat, this equals $\kappa^2$ exactly; the fit [Fig.~\ref{fig:nearthroat}(a)] holds to $2\times10^{-4}$ for
$x\le0.05r_0$ on $f_0=1.001$ and $1.0001$, with $\kappa r_0=0.49991$ and $0.49987$ ($x_h/r_0=0.010$, $0.0025$), against
$\Omega_Cr_0=0.50009$, $0.50000$ and coupled rates $0.5001$, $0.5000$. Near the black-hole limit the $\lambda_0=0$ rate thus
approaches the surface gravity of the would-be horizon, $\kappa\simeq1/(2r_0)$. The quadratic backgrounds, far from that limit,
also give $\Omega_Cr_0=0.499$--$0.520$ [Fig.~\ref{fig:nearthroat}(b)], a coincidence we leave open; there the bulk shifts the
coupled rate by up to $2.3\%$, and $r_0^2A_0/q^\psi_\sigma$ at the throat is $1.1$--$5.4$ against $0.252$--$0.258$ on the dilatonic
wormholes.

\begin{figure*}[t]
\centering
\includegraphics[width=\textwidth]{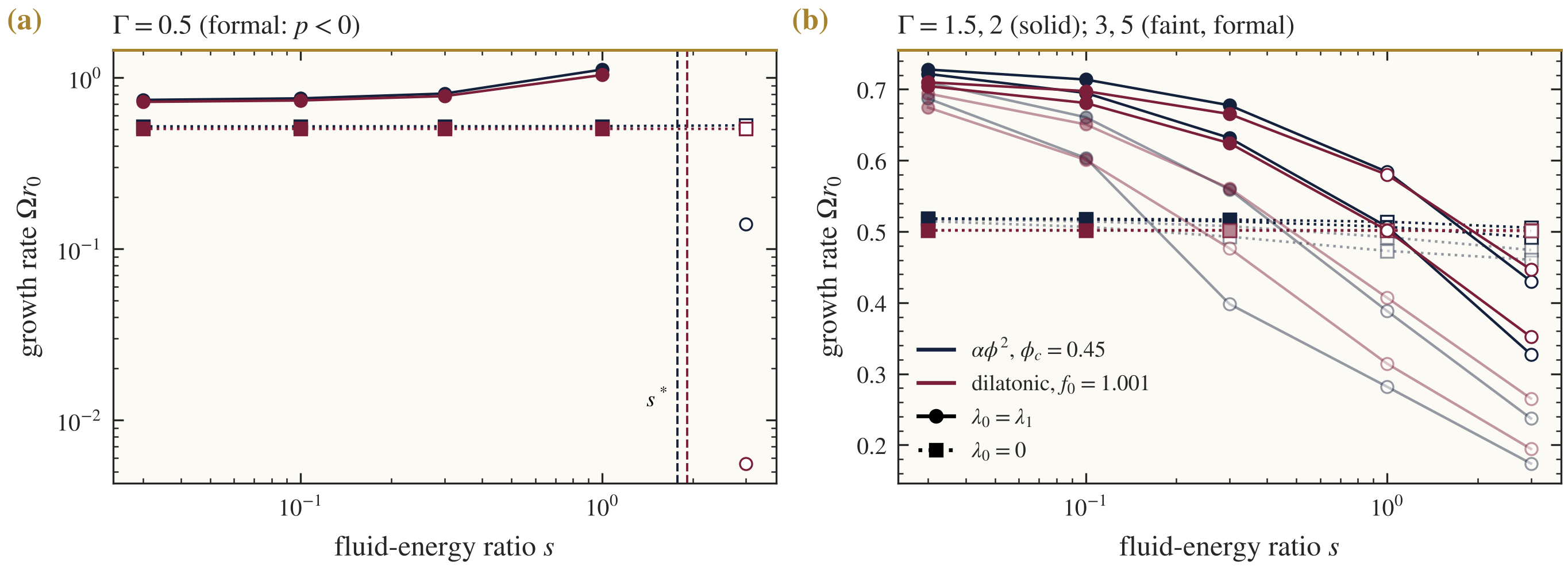}
\caption{Growth rates of shells with a polytropic fluid against the fluid-energy ratio $s$, for both shells (circles,
$\lambda_0=\lambda_1$; squares, $\lambda_0=0$) on the quadratic background with $\phi_c=0.45$ (navy) and the dilatonic wormhole with
$f_0=1.001$ (burgundy). Filled markers: $\mu_0>0$; open: $\mu_0<0$. (a) $\Gamma=0.5$ (formal, $p<0$), logarithmic axes; dashed lines,
the degenerate coupling $s^*$ of the $\lambda_0=\lambda_1$ shell, where its rate diverges (curves not joined across it). (b)
$\Gamma=1.5$ and $2$ (solid) and the formal cases $\Gamma=3$ and $5$ (faint).}
\label{fig:pressure}
\end{figure*}

Thin-shell wormholes in general relativity can be stabilised by the equation of state of the shell~\cite{Poisson:1995sv},
so we add the polytropic term of Eq.~\eqref{eq:shell}, re-solve the static junction conditions and evolve in time ($N=2000$
and $4000$, envelope of $|\psi(t,0)|$ fitted for $70\le t\le120$, reproducing the $\kappa_{\rm p}=0$ rates to $3\times10^{-3}$)
for $\Gamma=0.5$, $1.5$, $2$, $3$, $5$ and $s=0.03$, $0.1$, $0.3$, $1$, $3$, where $s=\kappa_{\rm p}e^{-\Gamma C_{\rm
th}}/|\lambda_1^{(0)}|$ is the fluid energy relative to the pressureless tension, on the quadratic background with
$\phi_c=0.45$ and the dilatonic wormhole with $f_0=1.001$ (Fig.~\ref{fig:pressure}). Only $\Gamma=1.5$ and $2$ are causal fluids
with positive pressure; $\Gamma=0.5$ ($p<0$) and $3$, $5$ ($dp/d\rho>1$) are formal tests. Since
$\lambda_1(s)=\lambda_1^{(0)}+(\Gamma-1)s|\lambda_1^{(0)}|$, for $\Gamma=0.5$ the $\lambda_0=\lambda_1$ shell reaches the negative zero of
Eq.~\eqref{eq:detM} at $s^*=1.774$ (quadratic) and $1.910$ (dilatonic), where $d_4=0$ and its rate diverges. The dust keeps
$\mu_0>0$ up to $s=2.31$, $0.69$, $0.51$, $0.34$, $0.20$ for $\Gamma=0.5$, $1.5$, $2$, $3$, $5$ ($\lambda_0=\lambda_1$, quadratic;
$2.21$, $0.69$, $0.51$, $0.34$, $0.20$ dilatonic) and $1.96$, $0.65$, $0.49$, $0.33$, $0.20$ ($\lambda_0=0$, quadratic; $2.00$,
$0.67$, $0.50$, $0.33$, $0.20$ dilatonic). Every sampled shell with $\mu_0>0$ grows, with $\Omega r_0\ge0.39$. The $\lambda_0=0$
rate stays within $0.012$ (quadratic) and $10^{-4}$ (dilatonic) of its pressureless value, since the fluid enters $\Omega_C$ only
through static constants; for $\lambda_0=\lambda_1$ and the physical fluids the rate falls from $0.73$ to $0.62$ at the largest
sampled $s$ with $\mu_0>0$. Beyond $s^*$, with $\mu_0<0$, the case $\Gamma=0.5$, $s=3$ gives $0.14$ (quadratic) and $0.006$
(dilatonic); the latter spans only $0.3$ e-folds over the fit window and is undecided.

\FloatBarrier
\section{Conclusions}
\label{sec:conclusions}

We have treated the thin shell at the throat of reflection-symmetric EsGB wormholes as a dynamical part of the solution,
with an action containing a tension, a curvature term $\lambda_0F(\phi)\bar R$ and scalar-dependent dust, and solved the
radial perturbations of the bulk and the shell together through the gauge-invariant master equation~\eqref{eq:psimaster}
and two throat conditions exactly quadratic in the frequency. The wormholes with $F=\alpha\phi^2$ are linearly unstable on
every hyperbolic background we computed, with $\Omega\eta_0\approx0.27$--$0.42$ at $\alpha/\eta_0^2=0.30$, and the instability
survives every curvature coefficient from $\lambda_0=-60$ to $10$, the rate being unbounded near the two degenerate values of
Eq.~\eqref{eq:detM}; below $\alpha/\eta_0^2\approx0.30$ the radial problem loses hyperbolicity in a layer at or near the throat
and has no well-defined growth rate. With the throat held fixed, the same equations reproduce the stability boundary of
Kanti, Kleihaus and Kunz~\cite{Kanti:2011yv}, but once the shell moves the wormholes on its stable side grow with
$\Omega r_0\approx0.71$ ($\lambda_0=\lambda_1$) and $0.50$ (tension and dust), the latter approaching the surface gravity
$\kappa\simeq1/(2r_0)$ of the would-be horizon. The fixed-throat stability therefore does not survive once the shell action
determines the boundary conditions, and a polytropic fluid on the shell does not restore it for any sampled shell with
positive dust rest mass. The total surface energy density of the shell is negative on all our backgrounds, so these
wormholes avoid exotic matter only if the tension and curvature terms are counted as part of the gravitational action.

Our analysis is linear and radial, covers a limited set of backgrounds and shells, and does not reproduce the no-shell
continuation of Ref.~\cite{Cuyubamba:2018jdl}, whose instability arises by a different mechanism. Whether some richer shell
matter can stabilise the throat, and whether the unstable throat collapses or expands, as in the phantom
case~\cite{Shinkai:2002gv,Gonzalez:2008xk}, are the natural next questions.

\begin{acknowledgments}
T.~Tangphati acknowledges COST action CA21106 and CA22113.
\end{acknowledgments}

\section*{Data availability}
The data that support the findings of this article are available from the author upon reasonable request.

\section*{Declaration of Competing Interest}
We wish to confirm that there are no known conflicts of interest associated with this publication and that there has been
no significant financial support for this work that could have influenced its outcome.

\bibliography{refs_stability}

\end{document}